\documentclass[11pt]{article}
\usepackage[T1]{fontenc}
\usepackage{lmodern,amsmath,amssymb,amsthm,graphicx,xcolor,booktabs}
\usepackage[letterpaper,hmargin=1in,vmargin=0.94in]{geometry}
\usepackage{microtype}
\definecolor{refblue}{RGB}{13,72,124}
\usepackage[colorlinks=true,linkcolor=refblue,citecolor=refblue,urlcolor=refblue]{hyperref}
\hypersetup{pdftitle={Optimal Size and Lifetime of the Two-Dimensional Toric Code at Low Temperature},
  pdfauthor={Qixiang Zhang and Zibo Miao},
  pdfsubject={Optimal terminal recovery for a passive quantum memory}}
\newtheorem{theorem}{Theorem}[section]
\newtheorem{lemma}[theorem]{Lemma}
\newtheorem{proposition}[theorem]{Proposition}
\newtheorem{corollary}[theorem]{Corollary}
\allowdisplaybreaks[1]
\title{Optimal Size and Lifetime of the\\
Two-Dimensional Toric Code at Low Temperature}
\author{Qixiang Zhang\thanks{\,Email: \href{mailto:mcOglory7@gmail.com}{\texttt{mcOglory7@gmail.com}}}%
  \enspace and\enspace Zibo Miao\thanks{\,Email:
\href{mailto:miaozibo@hit.edu.cn}{\texttt{miaozibo@hit.edu.cn}}}\\[0.4em]
  \normalsize School of Intelligence Science and Engineering,\\
  \normalsize Harbin Institute of Technology, Shenzhen, Shenzhen 518055, China}
\date{}
\begin{document}
\begingroup
  \makeatletter\let\@fnsymbol\@alph\makeatother
  \maketitle
\endgroup
\begin{abstract}
Increasing the side length of a toric code lengthens a logical error path but
also increases the number of bonds on which a pair can form. Which size
stores both logical qubits longest? We consider independent single-edge $X$
and $Z$ jumps with common creation, hopping and annihilation rates
$0<A\le H\le B$. We allow arbitrary recovery at readout, with no intervention
during storage. For each fixed entanglement-fidelity threshold in $(1/16,1)$,
the longest lifetime over all square tori is of order $B/(AH)$ as $A/B\to0$,
uniformly in $H/B$. Only sides two and three can attain it, with parallel
bonds counted separately. A local entropy estimate rules out diverging
sequences of sizes. We then compare signed network energies analytically
and show that side three outperforms every fixed side $L\ge4$. When $H=A$, omitting
four-defect states overestimates the leading lifetime by a factor
between $39/23$ and $143/69$, even though their equilibrium mass at
fixed size is of order $(A/B)^2$. As $H/B$ increases,
the optimum switches exactly once. We compute the first finite-temperature
shift of this boundary and show that its direction depends on the
readout threshold.
\end{abstract}

\section{Introduction}
How many physical qubits should a passive quantum memory use? In the
square toric code~\cite{Kitaev}, a longer noncontractible path can make
winding less likely after a defect pair forms. Yet doubling the side
length quadruples the number of bonds on which the bath can create a
pair. A comparison based on one isolated pair leaves open whether a
larger memory can do better once many pairs coexist. This competition
already appears in the finite-size relaxation study of Freeman
et al.~\cite{Freeman} and in the review of Brown et al.~\cite{Brown}.

We encode two logical qubits in the ground space, allow an arbitrary
decoder at readout, and ask how long the entanglement fidelity stays
above a fixed threshold $\theta$. At each temperature all integer sides
$L\ge2$ face the same creation, hopping and annihilation rates $A,H,B$.
For $q=A/B$ and $h=H/B$, the key issue is the order of optimization
and cooling. An expansion for every fixed $L$ still allows the best
side to diverge as $q$ decreases. We prove that
\begin{equation}\label{eq:intro}
 L(q)\longrightarrow\infty\quad\Longrightarrow\quad
 \frac{\tau_\theta(L(q))}{\sup_{L\ge2}\tau_\theta(L)}
 \longrightarrow0
 \qquad(q\downarrow0).
\end{equation}
The optimizing sizes therefore remain bounded.
For each fixed $L\ge4$ we then show that both limiting decay rates
exceed those at $L=3$. For sufficiently small $q$ the choice is between
eight and eighteen physical qubits, with a single switch as $h$ varies
(Theorems~\ref{thm:main} and~\ref{thm:window}).

\begin{figure}[tb]
\centering
\includegraphics[width=\linewidth]{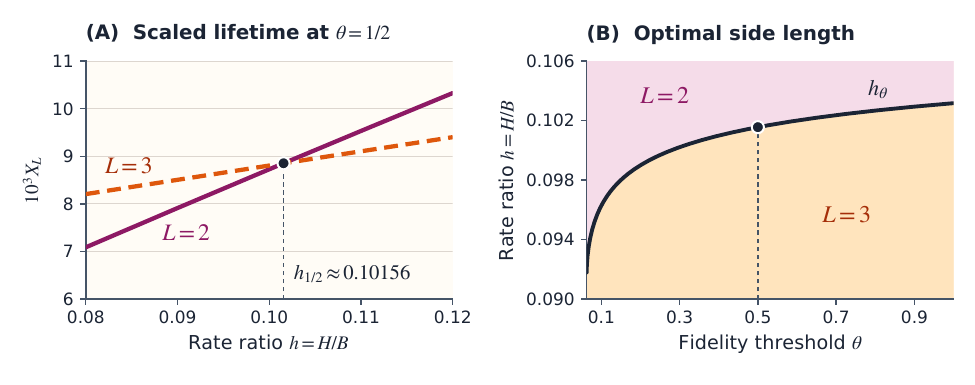}
\caption{\textbf{Optimal size at a fixed readout threshold.}
(A) Limiting scaled lifetimes $X_L=\lim Hq\tau_\theta(L)$ for
$\theta=1/2$. (B) The limiting crossing $h_\theta$ as the threshold
varies. Above the boundary side two wins, below it side three wins.
The curves solve the limiting equations in Section~\ref{sec:selection}.}
\label{fig:size}
\end{figure}

The threshold itself can change the winner at fixed rates. For example,
at $h=0.102$ and sufficiently small $q$, side two wins at $\theta=0.5$
and side three at $\theta=0.9$ (Figure~\ref{fig:size} and
Section~\ref{sec:examples}). A second effect arises when hopping is slow.
An intermediate four-defect configuration then changes the leading
lifetime even though the final state rarely contains four defects.
Corollary~\ref{cor:penalty} quantifies how much a two-defect truncation
can overestimate the storage time.

\paragraph{Relation to fixed-temperature information loss.}
Our companion manuscript~\cite{ZM} allows different rates in the two
error sectors. At fixed positive rates it proves exponential decay in
diamond norm towards an input-independent channel, uniformly in $L$,
and a longest lifetime of order $\log(1/\varepsilon)$ at threshold
$1/16+\varepsilon$ as $\varepsilon\downarrow0$. The rate constants may
deteriorate as the bath cools. Those estimates alone cannot decide
whether a growing lattice competes on the time scale $B/(AH)$.
Here we fix $\theta$, impose equal rates in the two sectors, and
resolve the dependence on the rates and the maximizing size. The decoding identity and signed row estimate carry over.
The new steps are to control local equilibration as $q$ vanishes and
compare decay rates and readout probabilities at the surviving sizes.

\paragraph{Relation to thermalization and loop averaging.}
Alicki, Fannes and Horodecki~\cite{AFH} bounded the relaxation time
of thermal dynamics in the two-dimensional model. Stengele et
al.~\cite{Stengele} established a modified logarithmic Sobolev
inequality for Abelian quantum doubles. For our initial state, a
global entropy bound can carry a volume factor. We instead estimate
the classical syndrome entropy on connected regions of either parity
and track the rate dependence explicitly. Gibbs preparation using
additional global operations~\cite{Ding} concerns different dynamics.

We build on the conditional-entropy and simultaneous-loop method of
Douglas and Mghirbi~\cite{DM}, who bounded the lifetime at a fixed
Bell-overlap threshold under a complete onsite Davies--Metropolis
bath in two dimensions. We adapt their deletion mask, minimum-mass
resampling and simultaneous guarantees. Our construction records the
syndrome of a tile as it leaves a shrinking region. This lets us use
a local entropy inequality for defects and compare changes of chains
modulo face boundaries. The resulting time is $o(B/(AH))$ on very
large tori, including when hopping is as slow as pair creation.

\paragraph{Proof outline.}
Sections~\ref{sec:entropy}--\ref{sec:sync} establish the size-uniform
estimate that rules out diverging sides. Section~\ref{sec:capacity}
expresses fixed-size decay through three signed network energies.
Section~\ref{sec:selection} uses paths on the displacement torus and
four-defect configurations to compare all fixed sizes.
Section~\ref{sec:window} accounts for the first correction to both the
decay rates and the optimal readout. Section~\ref{sec:examples}
compares the two sizes at fixed thresholds and bounds the error in
the computed finite-temperature crossings.

\section{Operational setting and results}\label{sec:model}
Consider the square toric code on $(\mathbb Z/L\mathbb Z)^2$, $L\ge2$, with a qubit on each
of the $2L^2$ edges. An edge is specified by an origin and a positive coordinate direction.
In particular, at $L=2$ the two parallel bonds are distinct qubits. We use the
four-dimensional simultaneous $+1$ space of the star $X$ and plaquette $Z$ checks. Let $V$
be an isometric encoding onto this space. The initial syndrome is empty.

Write $\Pi_s$ for the joint check projections, with $s$ the pair of binary defect patterns.
The Hamiltonian is scalar on each joint block. The dissipators, with convention $J\rho
J^\dagger-\{J^\dagger J,\rho\}/2$, are summed independently over edges $e$, types $i=X,Z$,
and indices $k$, with
\[
 J_{eik}=P_{ei}\sum_s c_{eik}(s)\Pi_s,\qquad
 \sum_k|c_{eik}(s)|^2=r(j),\qquad (r(0),r(1),r(2))=(A,H,B).
\]
Here $P_{ei}$ is the indicated one-qubit Pauli and $j$ counts the two incident defects of
its type, on the primal or dual lattice as appropriate. The same three rates apply to both
types and to every size. We assume $0<A\le H\le B<\infty$ and exclude coherent sums across
edges and additional $Y$ jumps. Define
\[
 q=A/B,\qquad b=\sqrt q,\qquad h=H/B,\qquad a=A/H,\qquad x=Hqt.
\]
We use $q\downarrow0$ as the low-temperature limit. For example, if
creating a pair costs $\Delta>0$ and detailed balance gives
$q=e^{-\beta\Delta}$, cooling corresponds to increasing the inverse
temperature $\beta$. We allow all three rates to vary with $q$. In
particular $ha=q$ and $x=Aht$. There is no control during storage and neither the bath nor
a measurement record is accessible. Let $\mathcal N_{L,t}$ include the encoding and the
evolution. For a normalized maximally entangled vector $\Phi$ of two four-dimensional
systems define
\[
 F_L(t)=\max_{\mathcal D}\langle\Phi|[(\mathcal D\mathcal
N_{L,t})\otimes\mathrm{id}](|\Phi\rangle\langle\Phi|)|\Phi\rangle,
 \quad \tau_\theta(L)=\inf\{t:F_L(t)\le\theta\}.
\]
The maximum ranges over all physical-to-logical quantum channels. We use the overlap
itself. The value for an input-independent channel is
$1/16$. Compactness gives continuity in $t$. An earlier decoder can
simulate a later one, so $F_L$ is nonincreasing. Throughout, $1/16<\theta<1$ is fixed.

\begin{theorem}[Low-temperature lifetime and optimal side]\label{thm:main}
For all sufficiently small $q$, uniformly over $q\le h\le1$, every maximizer belongs to $\{2,3\}$ and
\[
 \sup_{L\ge2}\tau_\theta(L)=\max\{\tau_\theta(2),\tau_\theta(3)\}
 =\Theta_\theta\!\left(\frac B{AH}\right).
\]
In fact $Hq\,\tau_\theta(L(q))\to0$ whenever $L(q)\to\infty$. If $(h,a)\to(h_0,a_0)$, the
limit of $Hq\sup_L\tau_\theta(L)$ is $\max(X_2,X_3)$, where the roots $X_L$ and their
explicit selection rule are given in Sections~\ref{sec:capacity} and~\ref{sec:selection}.
For every such limiting pair, $X_L<X_3$ for all fixed $L\ge4$.
\end{theorem}

In fixed time units, if $-\beta^{-1}\log R\to E_R$ for $R=A,H,B$ with finite limits and
$q\to0$, the limiting value of $\beta^{-1}\log\sup_L\tau_\theta(L)$ is $E_A+E_H-E_B$. No
assumption on polynomial prefactors is needed. Rates with $H<A$ are outside the theorem.

\subsection{Terminal recovery and winding statistics}
We recall the reduction in~\cite[Sec.~2 and Prop.~7.1]{ZM}.
Conjugating any encoded input, including a reference, by a physical
Pauli $E$ puts it in the block $s(E)$ on both sides. The Hamiltonian
commutator vanishes there and each dissipator summed over $k$ replaces
$E$ by $P_{ei}E$ at rate $r(j)$. The two Pauli sectors therefore evolve
as independent classical edge chains from zero. In one sector a jump
toggles the two endpoints of the bond. Detailed balance gives
$\pi(s)=b^{|s|}/Z$ on even syndromes, where $Z$ is the sum of the weights.

The boundary maps on the primal and dual lattices both have rank
$L^2-1$. Closed chains modulo face boundaries have two winding bits
measured by transverse cuts, also at $L=2$. For open chains a choice
of syndrome representative translates the two raw cut bits within
each syndrome. This leaves row maxima and absolute Fourier coefficients
unchanged. Let $p_t(s,z)$ be the single-sector probability of syndrome
$s$ and raw bits $z\in\mathbb F_2^2$. For a joint syndrome $u$ write
$p_{u,P}$ for its joint mass with logical Pauli $P$ in the induced
encoding basis. Then
\begin{equation}\label{eq:decode}
 F_L(t)=\sum_u\max_P p_{u,P}=\left(\sum_s\max_z p_t(s,z)\right)^2 .
\end{equation}
Let $V_u$ be the encoding followed by the chosen syndrome representative.
For decoder Kraus operators $K_j$, the contribution of block $u$ is
$\sum_P p_{u,P} w_{u,P}$, where
$w_{u,P}=\sum_j|\operatorname{Tr}(K_jV_uP)|^2/16$.
The operators $P/2$ form an orthonormal basis in the Hilbert--Schmidt
inner product. Parseval's identity and trace preservation give
\[
 \sum_P w_{u,P}
 =\frac14\operatorname{Tr}\!\left(V_u^\dagger
          \Big(\sum_j K_j^\dagger K_j\Big)V_u\right)=1.
\]
Thus the contribution is at most $\max_P p_{u,P}$. Correcting a most likely
logical Pauli in each syndrome block attains the bound~\cite[Sec.~2.7, Theorem~1]{Fletcher}.
Independence factors the joint maximum into two sector maxima, and
identical rates give the square in \eqref{eq:decode}.

For each nontrivial character $\chi(z)=(-1)^{\omega\cdot z}$, $0\ne\omega\in\mathbb F_2^2$,
set $v_s(t)=\sum_z\chi(z)p_t(s,z)$ and $D_\chi(t)=\sum_s|v_s(t)|$. The backward signed
generator is
\[
 (Q_\chi f)(s)=\sum_e r_e(s)[\sigma_e f(s^e)-f(s)],
\]
where $s^e$ toggles both endpoints, $r_e(s)=r(j)$ and $\sigma_e$ is the character of the
cut change. The signed row vector evolves by $v'=vQ_\chi$. In particular
$D_\chi(t)=\sup_{|f|\le1}|(e^{tQ_\chi}f)(0)|$ by conditioning on jumps. Fourier inversion
in four labels gives
\begin{equation}\label{eq:adv}
 F_L(t)\le(1+3\max_{\chi\ne1} D_\chi(t))^2/16.
\end{equation}

\paragraph{Strict decrease at finite times.}
Let $\mathcal K_u(s,s',w)$ be the transition probability from $s$ to
$s'$ with winding increment $w$ in time $u>0$. Every entry is positive.
Adding cycles to a chain of boundary $s\oplus s'$ realizes any $w$,
and every finite flip sequence has positive probability. At finite $t$
some row $p_t(s,\cdot)$ is nonuniform since $\delta_0 e^{tQ_\chi}\ne0$
by invertibility. With
$m_s=\max_z p_t(s,z)$, for each $s',z'$ we obtain
\[
 p_{t+u}(s',z')=\sum_{s,w}\mathcal K_u(s,s',w)p_t(s,z'\oplus w)
 <\sum_{s,w}\mathcal K_u(s,s',w)m_s .
\]
Maximizing over $z'$ and summing over $s'$ proves $F_L(t+u)<F_L(t)$.
By \eqref{eq:adv}, \eqref{eq:row} and the constant decoder, $F_L(t)\to1/16$.
Bracketing the unique root at two nearby times and using semigroup
continuity shows that $\tau_\theta(L)$ is continuous in the positive rates.

\subsection{A perimeter bound for the signed generator}\label{sec:row}
We use the signed row estimate of~\cite[Sec.~6]{ZM} in units that
exhibit its temperature dependence. On $L^2(\pi)$ the operator $Q_\chi$
is self-adjoint, with energy
$\sum_{\{s,s^e\}_e}\pi(s)r_e(s)(f(s)-\sigma_e f(s^e))^2$,
one term per undirected physical update. Then
\begin{equation}\label{eq:row}
 -Q_\chi\ge g L I,\quad g=2A\min(A+B,2H)/(A+B)\ge Hq,
 \quad D_\chi(t)\le e^{bL^2/2-gLt}.
\end{equation}
For completeness, choose a twisted direction and fix all but one row.
Lift its syndrome to cyclic bond bits by
$s_i=d_i\oplus u_{i-1}\oplus u_i$, with $d$ of the prescribed parity.
The two complementary lifts have equal weight. Multiplication by
$(-1)^{u_{\rm wrap}}$ makes the lifted function centered and turns
signed differences into ordinary ones. Each neighbor changes the
heat-bath probability of a one by at most $(B-A)/(2(A+B))$, counting
repeated neighbors twice. Thus common-uniform updates at unit rate
contract expected Hamming distance at rate $2A/(A+B)$. Applying
Lipschitz contraction to eigenfunctions gives the same lower bound
on the heat-bath gap. Physical flips dominate the three heat-bath
rates $A/(A+B),1/2,B/(A+B)$ by a factor $\min(A+B,2H)$.
Summing the conditional bounds over the $L$ rows gives the first
inequality. Point evaluation costs $\pi(0)^{-1/2}=\sqrt Z\le e^{bL^2/2}$.

For the ordinary syndrome law $\mu_s$ after time $s$, conditioning on all earlier jumps gives
\begin{equation}\label{eq:warm}
 D_\chi(s+t)\le\|\mu_s-\pi\|_{\rm TV}+e^{-gLt}.
\end{equation}
Indeed $|e^{tQ_\chi}f|\le1$ for $|f|\le1$, and its stationary mean absolute value is
bounded by its $L^2(\pi)$ norm.

\section{A low-temperature entropy inequality on connected regions}\label{sec:entropy}
The factor $e^{bL^2/2}$ in \eqref{eq:row} precludes a direct optimization over all side
lengths. We first prove a bound for the ordinary, unsigned syndrome process. Its usefulness
will depend on applying it to regions of random shape, not just the whole torus.

For $b$ sufficiently small put $m=\lfloor 1/(8\sqrt b)\rfloor\ge4$. If $L\ge4m$, partition
each coordinate into $\lfloor L/m\rfloor$ consecutive intervals of lengths between $m$ and
$2m$. Call their Cartesian products tiles. Let $S$ be any connected union of at least two
tiles (connectivity is by sides). Use only physical edges with both endpoints in $S$. On
the vertices of $S$ use the law $\pi_S(s)\propto b^{|s|}$ restricted to either prescribed
total parity. Write $\mathcal E_S$ for the Dirichlet form, one half the expected sum of the
rates times squared differences over all moves from the current state, and
\[
 \operatorname{Ent}_\mu G=\mu[G\log G]-\mu[G]\log\mu[G],\qquad G\ge0.
\]
We use $0\log0=0$ and natural logarithms. Constants $c,C>0$ below may change between
displays but are independent of $S,L,A,H,B$.

\begin{lemma}\label{lem:region}
For either parity,
\[
 \operatorname{Ent}_{\pi_S}(f^2)\le \frac{C\log^2(1/b)}{Hb}\,\mathcal E_S(f,f).
\]
\end{lemma}
\begin{proof}
It suffices to take $f\ge0$ since taking absolute values decreases the form. We use two
elementary entropy bounds. Normalize $\mu[u^2]=1$, $u\ge0$. The inequality $t^2\log
t^2-t^2+1\le C(1+\log_+t)(t-1)^2$ follows by Taylor expansion at one, continuity at zero
and comparison for $t\ge2$. Since $u_i\le\mu_i^{-1/2}$ on the support,
\begin{equation}\label{eq:weighted}
 \operatorname{Ent}_\mu(u^2)\le C\sum_i\mu_i(1+\log(1/\mu_i))(u_i-1)^2.
\end{equation}
If the Shannon entropy of $\mu$ is bounded, the center on the right can be replaced by any
$v\ge0$ with a corresponding constant, by $|1-v|\le\|u-v\|_2$. Alternatively, taking the
largest weight multiplier gives a bound by $2C(1+\log(1/\min_i\mu_i))\operatorname{Var}_\mu
u$, since $\mu[(u-1)^2]\le2\operatorname{Var}_\mu u$. The latter bound is homogeneous
without the normalization.

\paragraph{Motion in a pair of tiles.}
Two adjacent tiles form a rectangle $G$ in a lift, of bounded aspect ratio, with $n$
vertices, $2m^2\le n\le8m^2$, and $c\le nb\le1/8$. Let $\mu_j$ be uniform on configurations
with $j$ defects, $\Delta_{yz}f$ the difference under exchange of the two bits, and
\[
 S_j=\sum_{yz\in E(G)}\mu_j[(\Delta_{yz}f)^2],\qquad \ell=\log n.
\]
Then $\operatorname{Ent}_{\mu_j}(f^2)\le Cn\ell S_j$. To see this, uniformly permute $n$
labels, declaring the first $j$ labels occupied. Reveal the labels at vertices in an
independent random order. By the entropy chain rule, each step with $d$ sites remaining
contributes the expected entropy of the conditional second moments indexed by the $d$
possible labels at the next site $x$. Apply the variance bound above to their square roots.
Couple two completions by exchanging the current label and the proposed label at its
position $y$. By the reverse triangle inequality for norms, after averaging over the past
the contribution for a fixed order is at most
\[
 \frac{C\ell}{2d}\sum_{y\text{ remaining}}\mu_j[(\Delta_{xy} f)^2].
\]
Averaging the order, the coefficient per unordered pair apart from $C\ell$ is
$\sum_{d=2}^n(d-1)/(dn(n-1))\le1/n$. Implement each transposition along a
horizontal-then-vertical path and retrace all but its last step. Each intermediate
permutation preserves the uniform law. There are $O(\sqrt n)$ exchanges, and each edge is
used by $O(n^{3/2})$ paths counting repetitions, since one endpoint row or column is fixed.
Cauchy--Schwarz gives the claim.

\paragraph{Conditioning on a marked adjacent pair.}
Let $u_j=\|f\|_{2,\mu_j}$. For $j\ge2$ let $u_j^+$ be the norm under the law obtained by
choosing an oriented edge uniformly, occupying both ends, and placing the remaining $j-2$
defects uniformly. We claim
\begin{equation}\label{eq:trace}
 (u_j-u_j^+)^2\le C(n\ell/j) S_j.
\end{equation}
The analogous estimate for $u_j^-$, forcing two vacancies, has denominator $n-j$ when $n-j\ge2$.

We need two facts about the rectangular grid. The uniform variance of a function is bounded
by $C$ times the unnormalized sum of squared edge differences. Also, on the grid with one
point $x$ removed, any squared point difference is at most $C\ell$ times that sum on the
punctured grid. Indeed, extend to $x$ by copying one neighbor. All other neighbors can be
connected to it in the punctured, possibly truncated $3\times3$ neighborhood by paths of
length at most eight. This costs a constant factor. Reflect each coordinate of length $d$
into the sequence $0,\ldots,d-1,d-1,\ldots,0$ on a cycle of length $2d$. The sum of squares
of edge differences is multiplied by four. On the doubled torus the unnormalized Laplacian
eigenvalues are $\lambda_p=4\sum_i\sin^2(\pi p_i/(2d_i))\ge c|p|^2/n$ for centered
frequencies. The spectral gap proves the variance bound on the full rectangle. For a point
difference, Fourier inversion and Cauchy--Schwarz give a multiplier at most
$4(4n)^{-1}\sum_{p\ne0}\lambda_p^{-1}=O(\log n)$ by summing frequency shells.

Put $g(x,y)=\|f\|_{2,\mu_j(\cdot\mid x,y\text{ occupied})}$ for distinct points, and define
$g_1(x)$ by marking just $x$. The root mean square of $g(x,y)$ over uniform $y\ne x$ equals
$g_1(x)$, since there are $j-1$ other occupied points. Likewise the root mean square of
$g_1$ over uniform $x$ is $u_j$. First change the distribution of $x$ to degree weights
$\deg(x)/(2|E(G)|)$. Independent coupling and the reverse triangle inequality bound the
squared change by $C\operatorname{Var}_{\rm unif}g_1$. Exchange coupling across $xz$ bounds
$|g_1(x)-g_1(z)|^2$ by $(n/j)\mu_j[(\Delta_{xz}f)^2]$. The variance bound above thus costs
$CnS_j/j$.

Keeping the degree weights, change $y$ to a uniform neighbor of $x$. Use the
point-difference bound on the punctured grid for $g(x,\cdot)$, then average over $x$. For
each edge $yz$, exchange coupling gives
\[
 \begin{aligned}\sum_{x\notin\{y,z\}} |g(x,y)-g(x,z)|^2
 &\le \frac{n(n-1)}{j(j-1)}\mu_j\left[(\Delta_{yz} f)^2 {\bf1}_{y\text{
occupied}}\sum_{x\notin\{y,z\}}{\bf1}_{x\text{ occupied}}\right]\\
 &\le \frac{n(n-1)}{j}\mu_j[(\Delta_{yz}f)^2].\end{aligned}
\]
The weight of each $x$ is at most $C/n$. This proves \eqref{eq:trace}. Exchanging bits with
vacancies proves its other version.

\paragraph{Changing the defect number.}
On the prescribed parity class let $w_j\propto \binom{n}{j}b^j$. Successive ratios satisfy
$w_j/w_{j-2}\le(nb)^2/[j(j-1)]$. Thus the lowest layer has mass at least $1/2$, the entropy
of $w$ is bounded by a geometric tail, and $\log(1/w_j)\le C(j+1)\ell$ since $b\ge c/n$.
Apply \eqref{eq:weighted} with center the lowest-layer norm after normalization.
Telescoping from that layer gives
\[
 \operatorname{Ent}_w(u_j^2)\le C\ell\sum_{j\ge2}j w_j (u_j-u_{j-2})^2.
\]
Indeed, successive square-root weights $\sqrt{(j+1)w_j}$ have ratio at most
$\sqrt{3/2}\,nb<1$, so the weighted partial sums are bounded in $\ell^2$ by convolution
with a summable geometric sequence. All sums use the specified parity.

Insert $u_j^+$ and $u_{j-2}^-$ between the two norms. Couple them by clearing the same
uniform edge. The downward contribution from layer $j$, counted once by
reversibility, is
\[
 D_j=B w_j\sum_{yz\in E(G)}\mu_j\!\left[
 {\bf1}_{\{s_y=s_z=1\}}\big(f(s^{yz})-f(s)\big)^2\right],
\]
where $s^{yz}$ toggles the two endpoint bits. The reverse triangle inequality gives
\[
 w_j(u_j^+-u_{j-2}^-)^2\le\frac{n(n-1)D_j}{B|E(G)|j(j-1)}.
\]
This follows because the expected number of occupied edges in layer $j$ is
$|E(G)|j(j-1)/(n(n-1))$. For the other two differences use \eqref{eq:trace}. The factor $j$
cancels in the upper layer. In the lower layer the binomial ratio gives
\[
 \frac{j w_j}{n-j+2}
 =\frac{b^2(n-j+1)}{j-1}w_{j-2}\le Cw_{j-2}.
\]
Combining the three differences and using $|E(G)|\ge n-1$ gives
\[
 \sum_{j\ge2}j w_j(u_j-u_{j-2})^2
 \le Cn\ell\sum_j w_j S_j+\frac{Cn}{B}\sum_{j\ge2}D_j .
\]
Adding the within-layer entropies proves the bound with constant
$Cn\ell^2/H$ on $G$, since the motion form is $H\sum_j w_j S_j/2$ and $B\ge H$.

\paragraph{Arbitrary connected tile sets.}
Under $\pi_S$ the tile parities have product weights conditioned on total parity, with
odd-to-even ratios $r_i=\tanh(|G_i|\operatorname{atanh} b)$ for tiles $G_i$. Thus $r_*\le
r_i\le1$ for an absolute $r_*>0$. Given these parities the interiors are independent. Write
$F$ for the conditional expectation of $f^2$ given the parities. By the chain rule and
product tensorization the internal entropy is bounded by the sum of single-tile conditional
entropies averaged over the exterior. Each term is bounded by the corresponding entropy for
a neighboring pair, and a pair need be chosen at most twice.

We bound the remaining entropy of $F$. Order the tiles along a depth-first traversal of a
spanning tree, outputting even-depth vertices on first entry and odd-depth vertices on last
exit. Consecutive outputs have tree distance at most three. After an even entry the next
child is either an odd leaf or leads immediately to an even grandchild. After an odd exit
the even parent leads to another such child or back to the odd grandparent, who exits or
enters an even child. An even leaf returns to its odd parent, who exits or enters another
even child. This also covers a path ending at the root.

For $n_S$ ordered tile parities $p_i$ set $\xi_0=0$ and
$p_i=\xi_{i-1}\oplus\xi_i$. The other endpoint
$\xi_{n_S}=\bigoplus_i p_i$ is fixed. This gives a bijection with the
interior spins. Interior spins have the Ising chain law with bond couplings
$J_i=-\log(r_i)/2$. We give the entropy comparison explicitly. The matrix $R$ of
single-neighbor total variation influences has bandwidth one and row sums bounded by
$\rho=\tanh(2\max_i J_i)<1$ uniformly. The two influences are
$[\tanh(J_l+J_r)\pm\tanh(J_l-J_r)]/2$ at an interior site. Fixed neighbors only remove
entries. All single-site conditional probabilities, including those given a prefix, are
bounded away from zero and one.

Scale $f$ so that $\mu[F]=1$ under this spin law $\mu$ and put $\nu=F\mu$. Let
$\delta_i$ be the total variation distance of the two full single-spin conditionals at the
same exterior. Given a common prefix ending before $i$, couple the two conditional suffix
laws by random-scan heat baths, maximally coupling updates at the same coordinate. Start
with their specified marginals and take a stationary Ces\`aro limit. Stationarity at each
coordinate gives the mismatch vector $p\le\mathbb E_\nu[\delta\mid\text{prefix}]+R_{\rm
suffix}p$ by changing neighbors one by one. Thus the prefix prediction distance at $i$ is
bounded by the $i$th row of $M=\sum_{k\ge0}R^k$ applied to these conditional errors. Row
sums of $M$ are bounded by $1/(1-\rho)$. Column sums are at most $\sum_{k\ge0}(2k+1)\rho^k$
by bandwidth. Writing $e_i$ for that prefix prediction distance, weighted
Cauchy--Schwarz and Jensen give
\[
 \sum_i\mathbb E_\nu e_i^2
 \le \|M\|_\infty\|M\|_1\sum_j\mathbb E_\nu\delta_j^2 ,
\]
where the two matrix norms are the maximum row and column sums.
The relative entropy chain rule and the uniform quadratic upper bound
on binary relative entropy in terms of $e_i$ now give
\[
 \operatorname{Ent}_\mu F\le C\sum_i\mathbb E_\nu\delta_i^2
 \le C\sum_i\mathbb E_\mu\operatorname{Ent}_i F,
\]
by Pinsker's inequality and conditional normalization. Zero densities follow by positive approximation.

Each spin resampling is a heat bath on two consecutive parities. Its conditional entropy is
at most a constant times the conditional variance of $\sqrt F$ by the binary bound above.
Route the simultaneous flip of its endpoints along at most three actual tile edges,
toggling the two incident parities at each step. Intermediate states differ from the
initial state in at most two bits, giving weight ratio at most $r_*^{-2}$. The conditional probability of the alternative pair of parities
is at least $r_*^2/(1+r_*^2)$. Squaring the telescoping differences and
changing variables at each step thus bounds the sum by a constant times the sum of actual
pair conditional variances. Each actual edge occurs only a bounded number of times because
endpoints are within distance three and the degree is at most four. Finally
$\operatorname{Var}\sqrt F\le\operatorname{Ent}F$ by Jensen applied to the square-root
likelihood ratio. For neighboring tiles $G_i,G_j$, put $G=G_i\cup G_j$ and
let $p_{-ij}$ denote all other tile parities. We have
\[
 \mathbb E\,\operatorname{Ent}_{p_i,p_j\mid p_{-ij}} F
 \le \mathbb E\,\operatorname{Ent}_{s_G\mid s_{S\setminus G}}(f^2).
\]
Indeed, given $p_{-ij}$ the exterior configurations are independent of the pair.
Convexity of entropy permits averaging over these configurations, and the
chain rule on $G$ bounds the entropy of the conditional mean by the full
pair entropy. The rectangle inequality now finishes the proof because
each physical edge is counted in at most four pairs and
$n\ell^2\le C\log^2(1/b)/b$.
\end{proof}

\section{Local equilibration with a record of departing tiles}\label{sec:clocks}
The following construction adapts the random-cut and simultaneous-loop ideas of Douglas and
Mghirbi~\cite{DM}. We track only the syndrome on a shrinking union of tiles. In particular,
the entropy in Lemma~\ref{lem:region} does not have to control the distribution of a
microscopic error chain inside a fixed syndrome class.

Throughout this section $L\ge b^{-8}$. Put $d=\lceil b^{-6}\rceil$, $k=\lfloor L/m\rfloor$,
and $K=\lfloor k/d\rfloor$. Group consecutive tiles along each axis into $K$ intervals of
lengths between $d$ and $2d$ tiles, forming a periodic grid of cells. In particular $K\ge c
b^{-3/2}$. We take $b$ small enough for all fixed geometric neighborhoods used below to
lift without wrapping around the entire torus. Set
\[
 T=C_0\frac{\log^3(1/b)}{Hb},\qquad \Gamma=2B.
\]
On each physical edge put an independent rate-$\Gamma$ Poisson process of attempts, each
with a fresh independent uniform mark. Flip with probability $r_e(s)/\Gamma$, otherwise
stay. This gives the prescribed continuous-time chain. Condition on the attempt times and
edges, called the clocks, but not the marks.

\paragraph{Backward construction and forward observations.}
Take as target $D$ the union of two neighboring cells. Start at $T$ with $D$ and inspect
the clocks backwards. If either endpoint of an attempt lies in the current union of tiles,
retain the attempt and add both endpoint tiles. Otherwise ignore it. Denote by $S_t$ the
region determined by times strictly later than $t$. Forward in time the region starts at
$S_0$ with no defects. For a retained attempt perform its update within the region just
before that attempt. If the backward step added a tile, now reveal the entire post-update
defect pattern of that tile and remove it. Ignored attempts do not touch the current
region. Thus the retained outcomes alone determine all exit values and the final syndrome
in $D$. Conversely, given exit values, outside evolution is determined by the empty initial
exterior and the ignored marks. These observations are analytical devices, not information
supplied to the decoder.

Let $\nu_t$ be the conditional law in $S_t$ given all clocks and the exits up to time $t$.
To determine its parity, subtract each revealed parity from the initially even parity. Use
the reference $\pi_{S_t}$ with that parity. Write $f_t=\nu_t/\pi_{S_t}$
and $J_D(t)=\mathbb E\,D_{\rm KL}(\nu_t\Vert\pi_{S_t})$.
We abbreviate $J_D$ to $J$ while the target is fixed.

\begin{lemma}\label{lem:cone}
For $C_0$ sufficiently large, uniformly over targets and the stated rates and sizes,
\[
 J(T)\le C d^2\exp[-cHbT/\log^2(1/b)]=o(1).
\]
\end{lemma}
\begin{proof}
For a retained attempt on $e$, first consider its update alone under the current reference
$\pi$. Its kernel $U_e$ is reversible. Its spectrum lies in $[0,1]$ by laziness. For
density $f=\nu/\pi$, couple $X\sim\pi$ and $Y\mid X\sim U_e(X,\cdot)$. The entropy loss is
the mean conditional entropy of $f(X)$ given $Y$, by stationarity and reversibility. It
dominates the mean conditional variance of $\sqrt{f(X)}$, namely
\[
 \langle\sqrt f,(I-U_e^2)\sqrt f\rangle_\pi
 \ge \langle\sqrt f,(I-U_e)\sqrt f\rangle_\pi
 =\Gamma^{-1}\mathcal E_e(\sqrt f,\sqrt f).
\]
Here $\mathcal E_e$ uses the physical rate. For a departure the conditional reference on
the remaining tiles is precisely the new parity-restricted law. For post-update law $\nu'$
and departing pattern $Y$ the chain rule reads
\[
 D_{\rm KL}(\nu'\Vert\pi)=D_{\rm KL}(\nu'_Y\Vert\pi_Y)
  +\mathbb E_{\nu'_Y}D_{\rm KL}\big(\nu'(\cdot\mid Y)\Vert\pi(\cdot\mid Y)\big).
\]
Only the last term is carried forward. Thus removal cannot increase
entropy on average.

For $0\le u<v\le T$, let $\mathcal I_{u,v}$ consist of attempts $(t,e)$
in $(u,v]$ with both endpoints in $S_t$. Discard the nonnegative
expected losses at departures. The Poisson insertion identity gives
\[
\begin{aligned}
 J(u)-J(v)
 &\ge \mathbb E\!\sum_{(t,e)\in\mathcal I_{u,v}}
       \Gamma^{-1}\mathcal E_e(\sqrt{f_{t-}},\sqrt{f_{t-}})\\
 &=\int_u^v\mathbb E\,\mathcal E_{S_t}(\sqrt{f_t},\sqrt{f_t})\,dt
 \ge \frac{cHb}{\log^2(1/b)}\int_u^v J(t)\,dt .
\end{aligned}
\]
To justify the equality, condition on the number of attempts on each
edge, integrate their uniform times and use
$n\Pr(N=n)=\Gamma T\Pr(N=n-1)$. This replaces the sum over points
by an integral with a point inserted at $t$ on $e$. The strict future
determines $S_t$. If both endpoints lie in $S_t$, the new point is
retained but adds no tile. The backward construction therefore assigns
every earlier attempt its original role. Coupling the earlier marks
identically leaves all earlier exits unchanged. Conditional on these
exits and the clocks, the pre-update density in the augmented history
is exactly the original $f_t$, since the new mark is independent.
The intensity cancels $\Gamma^{-1}$. The last inequality uses
Lemma~\ref{lem:region}.
For each finite system the entropy is bounded and changes only at attempts, so its
expectation is Lipschitz. Integration gives exponential decay from $J(0)$.

The probability of any backward chain of $n$ successive inter-tile crossings from $D$ in
strictly decreasing times is at most
\begin{equation}\label{eq:chain}
 |D|_{\rm tiles}(8e m\Gamma T/n)^n.
\end{equation}
There are at most four choices of each next tile and $2m$ choices of the crossing edge. The
ordered factorial moment is $(\Gamma T)^n/n!$ even for repeated edges. The target contains
at most $8d^2$ tiles and has coordinate diameter at most $4d$. Since $H\ge Bb^2$, $m\Gamma
T/d=O(b^{5/2}\log^3(1/b))\to0$ uniformly. The initial region is inside a square of side
$O(d+n)$ if the longest chain has length $n$. Summing the geometric tail from $n\ge100d$
gives $\mathbb E|S_0|_{\rm tiles}\le Cd^2$. At the empty pattern the relative entropy is at
most $b|S_0|_{\rm vertices}$, giving $J(0)\le Cbm^2d^2\le Cd^2$. Choose $cC_0>14$.
\end{proof}

\section{From local resampling to uniform loss of the logical label}\label{sec:sync}
We give the synchronization argument because high success probability for a single
translation does not justify independently translating many overlapping regions.

\paragraph{One operation.}
At time $T$ mark each vertex as deleted, conditionally independently given its bit $s_v$,
with probability $(b/2)b^{-s_v}$. In each cell choose the first deleted vertex in a
deterministic order as representative, shared by all incident grid edges. The chance that
at least one of two neighboring cells has none is at most $2\exp(-bm^2d^2/2)$. Use one
operation per positive grid edge, with target $D$ as above. For a fixed mask let $\iota$
flip both representative bits, acting as the identity if either is missing. In the
reference joint law of the syndrome and mask, a deleted vertex has weight $b/2$ for either
bit. Hence $\iota$ preserves this joint law, including its parity restriction.

Condition on clocks and exits. Adding the same mask kernel to the actual and reference laws
preserves their total variation distance. The triangle inequality, Pinsker and Jensen give
an expected distance of at most $\sqrt{2J_D(T)}$ between the actual joint law and its image
by $\iota$. Since the mask is fixed by $\iota$, this is an average of conditional
distances, not a bound for every mask.

The operation preserves the joint law of clocks, flip/stay outcomes
and mask. It changes only retained outcomes. At fixed clocks write $r,o$ for retained and
ignored outcomes, $y(r)$ for exits and $s(r)$ for the target pattern. The joint weight
factors as
\[
 P_R(r)P_O(o\mid y(r))M_D(m_D\mid s(r))M_{\rm out}(m_{\rm out}\mid y(r),o).
\]
This follows by multiplying sequential attempt probabilities and then the mask likelihoods.
The retained process has no input from the ignored process. Thus conditioning also on
ignored outcomes and the exterior mask does not alter the target posterior given clocks,
exits and interior mask. The last display also shows how to compute the posterior locally.
On the fiber of the current exit values only $P_R M_D$ matters. Recompute these exits from
the current history at each operation.

With these conditioning data let $p_s$ denote the target posterior, and give the operation
a bit $z$ and two independent random seeds. If both representatives exist, declare success
at $s$ with probability $m_s/p_s$, $m_s=\min(p_s,p_{\iota s})$, using one seed. Zero-mass
inputs may be defined arbitrarily. On success with $z=1$ use the other seed to redraw the
entire retained history from its posterior at $\iota s$. Otherwise leave it unchanged. For
missing representatives declare failure. At fixed $z=1$ each history of mass $w$ in group
$s$ loses $wm_s/p_s$ and receives $wm_{\iota s}/p_s$, so the full data law is invariant. At
$z=0$ this is immediate. With representatives present the conditional failure is exactly
the posterior total variation distance. Seeds are fresh at every operation, hence
invariance holds after every prefix for every predetermined bit vector.

If the backward region extends farther than $d$ tile steps from $D$, instead declare
failure and act identically. This depends only on clocks, so preserves the same law. Its
test needs inspection to depth at most $d+1$ in tile distance. Taking the
supremum over neighboring cell pairs in Lemma~\ref{lem:cone} gives the
unconditional failure bound, uniform over operations and fixed bit vectors,
\[
 \delta_b=2e^{-bm^2d^2/2}+\sqrt{2\sup_D J_D(T)}
              +8d^2(8e m\Gamma T/d)^d=o(1).
\]
On success with bit one, ignored outcomes and exits are unchanged. The difference of the
two final physical chains has boundary exactly the representative pair. It is supported in
a contractible lifted rectangle containing the enlarged target, even if the region itself
has holes. Hence modulo face boundaries it is exactly the class of the fixed
horizontal-then-vertical path between the representatives in the two cells. This comparison
takes place in the quotient of all chains by face boundaries.

\paragraph{Simultaneous guarantees.}
In cell coordinates use periodic maximum distance. The read and write sets of a truncated
operation lie within distance 10 of its source. Cell widths are at least $d$ tiles, and
only the target and its $d+1$ neighborhood are needed. For posterior sampling, order the retained attempts by their local clock
times. Each operation reads the current flip/stay outcomes of those attempts
and recomputes its exits locally. Color operations in advance with conflicts
for source distances at most 50. Greedy coloring needs at most $Q=2(101)^2$ colors. Execute
in color order, with disjoint operations within a color. Direct conflicts forward in this
order. Ancestors and descendants, including the operation itself, lie within $R=50Q$ and
each set has size at most $N=2(2R+1)^2$.

Fix the original data and independent operation seeds but not the bits. Call an edge
guaranteed if each descendant succeeds for every assignment of that descendant's ancestor
bits. This condition requires no actual bit choices. Each assignment extends to a fixed
global vector, so prefix invariance and a union bound give failure at most $N2^N\delta_b$,
without conditioning on earlier successes. Compare any two vectors differing only on
guaranteed bits. Any operation affected by a difference is a descendant and succeeds in
both runs. Its increment in the chain quotient depends only on its bit and the unchanged
mask. Unaffected operations have equal increments. The final difference in the quotient is
thus the sum of exactly the paths whose guaranteed bits differ.

For finite dependence one more test is needed. All counterfactual computations for one
guarantee read initial histories within $2R+10$ cells of its source, since one takes
descendants and then their ancestors. Revoke the guarantee if a decreasing chain of $d$
inter-tile crossings starts anywhere in this neighborhood. By \eqref{eq:chain} the extra
probability is at most
\[
 4(4R+21)^2d^2(8e m\Gamma T/d)^d=o(1).
\]
This test changes no operation. In the absence of such a chain the full initial histories
there, including masks, are determined by independent original clocks and marks in the
enlarged neighborhood, since tracing any dependence farther would require such a chain.
Evaluate this revocation test first. It uses only clocks in the
enlarged neighborhood. Assign each bond clock and its marks to the
cell of the origin, each mask seed to its vertex cell, and each
operation seed to the source cell. Distinct cells carry independent
collections of these inputs. Thus with $W=2R+20$, final bad-edge indicators are functions
of independent seeds within distance $W$ and each shares seeds with at most
$D_0=2(4W+11)^2$ others. These absolute constants precede the choice of $b$. For
sufficiently small $b$ the total bad probability is at most $6^{-(D_0+1)}$.

\paragraph{Topology and the terminal law.}
If cycles of guaranteed edges fail to span both winding directions, choose a nonzero
cohomology class annihilating their span. Its restriction to the guaranteed subgraph is a
coboundary. To see this, assign vertex values by integration along spanning forests, using
the vanishing on cycles. Subtracting this coboundary extended to all vertices gives a
cocycle supported on bad edges. Its dual is an even graph of nonzero homology and contains
a noncontractible simple cycle of length $n\ge K$. On any specified cycle at least
$n/(D_0+1)$ indicators can be chosen with disjoint seeds by greedy selection. Counting
nonbacktracking walks gives failure probability at most
\[
 \sum_{n\ge K}4K^2 3^{n-1}6^{-n}=\tfrac83 K^2 2^{-K}.
\]
The chosen representative paths realize the same windings as the grid. Fix a chain inside
each represented cell from its representative to a common integer center. For a grid edge
the representative path, both such connectors and the standard center line form an even
chain in a contractible two-cell rectangle. In a grid cycle the connectors cancel in pairs.
The regular center lines wrap once in each coordinate direction.

Now sample independent fair operation bits. Let $\mathcal G$ be the final set of
guaranteed edges and let $E$ be the event that its cycles span both winding
directions. The original random inputs and operation seeds determine $\mathcal G$
before any bit is drawn. Let $\mathcal F$ be the sigma-field generated by those
inputs and seeds together with the bits outside $\mathcal G$. Thus $E$ is
$\mathcal F$-measurable and the remaining bits are conditionally independent and
fair. Write $(S_*,Z_*)$ for the syndrome and raw label after all operations. Given
$\mathcal F$, flipping the bits on any guaranteed cycle permutes their assignments,
fixes $S_*$ and translates $Z_*$ by the winding of the cycle. On $E$ each nontrivial
character changes sign under some such translation. Consequently
\[
 v_s^{\mathcal F}:=
 \mathbb E[{\bf1}_{\{S_*=s\}}\chi(Z_*)\mid\mathcal F]=0
 \qquad\text{on }E .
\]
Everywhere $|v_s^{\mathcal F}|\le\Pr(S_*=s\mid\mathcal F)$. By invariance for
each fixed bit vector, the unconditional law of $(S_*,Z_*)$ is the original law
at time $T$. Hence
\[
 D_\chi(T)=\sum_s|\mathbb E v_s^{\mathcal F}|
 \le \mathbb E\!\left[{\bf1}_{E^c}\sum_s|v_s^{\mathcal F}|\right]
 \le \Pr(E^c)\le \tfrac83 K^2 2^{-K}.
\]
This controls the average over observed syndromes and tends to zero uniformly
since $K\ge c b^{-3/2}$.

\subsection{A bound uniform in the size and all admissible rates}
\begin{proposition}\label{prop:uniform}
Let $\eta=(4\sqrt\theta-1)/3$. For sufficiently small $b$, uniformly
in $L$ and $q\le h\le1$,
\begin{equation}\label{eq:needed}
 Hq\tau_\theta(L)\le C\big[b\log^3(1/b)+\sqrt b\big]+\frac{\log(2/\eta)}{L}.
\end{equation}
In particular $Hq\tau_\theta(L(q))\to0$ along any sequence $L(q)\to\infty$.
\end{proposition}
\begin{proof}
For $L\ge b^{-8}$ we just obtained $D_\chi(T)\le\eta$ at scaled time $C_0 b\log^3(1/b)$.
For $4m\le L<b^{-8}$ apply Lemma~\ref{lem:region} to the full torus. The entropy of the
ordinary density $f_t$ decreases at rate at least $4\mathcal E(\sqrt{f_t},\sqrt{f_t})$, by
detailed balance and $(u-v)\log(u/v)\ge4(\sqrt u-\sqrt v)^2$. The initially singular
density is handled by continuity from positive times. Initial entropy is at most $bL^2$, so
total variation after time $s$ is at most $\sqrt{bL^2/2}\exp[-cHbs/\log^2(1/b)]$. Taking
$s=C_1\log^3(1/b)/(Hb)$ with large absolute $C_1$ makes this at most $\eta/2$ for
sufficiently small $b$. By \eqref{eq:warm} another scaled time $\log(2/\eta)/L$ suffices.
Finally for $L<4m$, \eqref{eq:row} gives scaled time $bL/2+\log(1/\eta)/L$. These three
bounds and \eqref{eq:adv} give \eqref{eq:needed}.
\end{proof}

\section{Vacuum capacities and a finite set of sizes}\label{sec:capacity}
Proposition~\ref{prop:uniform} controls large sides. We now fix $L$.
All estimates indexed by $L$ below may depend on it but are uniform
over the admissible rates.

\paragraph{A uniform-in-time vacuum estimate.}
For a nontrivial character define the capacity
\[
 C_\chi=\min_{f(0)=1}\sum_{\{s,s^e\}_e}
 \frac{b^{|s|}r_e(s)}{Hq}\big(f(s)-\sigma_e f(s^e)\big)^2.
\]
Each undirected update in the syndrome multigraph occurs once. The conductance is
independent of orientation. Clipping to $[-1,1]$ cannot increase the energy, and
compactness gives a minimizer $\phi$. Differentiation at every nonvacuum vertex gives
$Q_\chi\phi=0$ there. Taking the inner product with $\phi$ in the unnormalized Gibbs weight
gives $-Q_\chi\phi(0)/(Hq)=C_\chi$. By \eqref{eq:row}, $C_\chi\ge L$ since the vacuum alone
contributes one to the squared norm.

For this paragraph write $v_s$ as a function of scaled time $x$. By reversibility of the
ordinary syndrome process its probability at $s$ from zero is $b^{|s|}$ times the
probability of zero from $s$, at the same time. Consequently
$\sum_{s\ne0}|v_s|\le\delta_L:=Z-1=O_L(q)$, since only even patterns occur. Set $y=\sum_s
v_s\phi(s)$. Then $y(0)=1$, $y'=-C_\chi v_0$ and $|y-v_0|\le\delta_L$. Variation of
constants gives
\[
 |y(x)-e^{-C_\chi x}|\le\delta_L(1-e^{-C_\chi x}),\qquad
 |v_0(x)-e^{-C_\chi x}|\le2\delta_L.
\]
In particular the estimate tolerates diverging capacities. Inverting the three signed
masses and the ordinary vacuum mass, replacing the latter by one, gives a maximum at the
zero label for the approximating distribution (all three exponentials are positive). Its
error per label is at most $7\delta_L/4$. The nonvacuum contribution to the hit probability
is at most $\delta_L$. Thus \eqref{eq:decode} yields
\begin{equation}\label{eq:vac}
 F_L(x/(Hq))=\left(\frac{1+\sum_{\chi\ne1}e^{-C_\chi x}}4\right)^2+O_L(q)
\end{equation}
uniformly in $x\ge0$ and $q\le h\le1$. The estimate uses no separation of individual
defect-pair excursions.

\paragraph{What survives the low-temperature limit.}
In the layer with $2k$ defects the movement weight is $q^{k-1}$ and an upward edge has
weight $q^k/h$. Keep only vacuum-to-pair edges of weight $1/h$, pair motion of weight one,
and pair-to-four edges of weight $a=q/h$. Denote the minimum by $C_\chi^*(h,a)$. All
omitted weights are at most $q$. Extending a clipped minimizer by zero therefore gives
\[
 0\le C_\chi-C_\chi^*(h,a)\le4N_L q,
\]
where $N_L$ is the number of undirected updates in the full syndrome multigraph. A
four-defect vertex of positive degree in the truncated network can be eliminated by
taking the arithmetic mean of its incident signed pair values.

For $L\ge3$ every vacuum neighbor corresponds to a unique physical edge. Assigning its sign
to that neighbor makes all vacuum terms zero, so the minima are bounded by a size-dependent
constant independent of the ratios. At $h_0=0$ define the limiting network by enforcing
these vacuum terms as exact constraints. At $h_0>0$ use the ordinary weights. Along any
sequence $(h,a)\to(h_0,a_0)$ the minima converge. A limiting minimizer gives the upper
bound, and a convergent subsequence of clipped minimizers gives the lower bound, satisfying
the constraints when $h\to0$. For $L=2$ a twisted pair of parallel edges gives
$(1-u)^2/h+(1+u)^2/h\ge2/h$. Thus every limiting capacity at side two is infinite if
$h_0=0$.

Write $X_L$ for the crossing time of the limiting right side of \eqref{eq:vac} with
$\theta$. Finite limiting capacities are positive, so the curve decreases strictly from one
to $1/16$. In the exceptional infinite case set $X_2=0$ since at each positive scaled time
the limit is $1/16$. Comparing at two fixed times bracketing the root (or one arbitrary
positive time in the exceptional case) proves $Hq\tau_\theta(L)\to X_L$ along the sequence.

\paragraph{Tightness before taking limits.}
At $L=3$, the same bounded trial potential and \eqref{eq:vac} give
$Hq\tau_\theta(3)\ge\kappa_\theta>0$ uniformly at small $q$. To see this, choose $x>0$
small enough that replacing all three capacities by the common upper bound still gives a
value strictly above $\theta$. Together with \eqref{eq:needed} this proves both the
two-sided order and the existence of an integer $M_\theta$ such that all $L>M_\theta$ are
strictly worse than side three. Only now can we pass to the maximum of finitely many
limiting roots. In particular a factor diverging or vanishing logarithmically cannot
multiply the asserted lifetime scale uniformly.

\paragraph{Winding bound.}
For $L\ge3$ and $j$ twisted directions,
\begin{equation}\label{eq:winding}
 C_\chi^*(h,a)\ge\frac{4jL^2}{L-2+4h}.
\end{equation}
In a twisted row, from each of its $L$ starting vertices traverse the positive bonds
successively, returning to the vacuum. Multiplying the potentials by the accumulated signs
makes the endpoint difference two. The first and last steps are vacuum edges. Allocate half
their conductance to the path, and allocate full conductance to each of the $L-2$
movements. Each vacuum edge is used twice, each movement once (the defect not on the moving
bond identifies the starting point). Distinct rows and directions use distinct physical
bonds. Weighted Cauchy--Schwarz along each path costs resistance $4h+L-2$. Sum over the
$jL^2$ paths and pass to the limit for hard constraints.

For fixed $h$ the bound~\eqref{eq:winding} grows linearly with $L$.
For small $L$, the paths used here omit motion transverse to the chosen
row and all four-defect contributions. Section~\ref{sec:certificate}
includes both effects in a strict comparison with side three for
every $L\ge4$.

\subsection{The cost of parallel bonds when hopping is slow}
\begin{proposition}\label{prop:two}
For $L=2$ define the matrix
\[
 M=\begin{pmatrix}
 -8A&4A&0\\
 2B&-(2A+2B+4H)&2A\\
 0&4B&-8B
 \end{pmatrix}.
\]
At all admissible rates,
\begin{equation}\label{eq:three}
 4\sqrt{F_2(t)}-1=2(1,0,0)e^{tM}\mathbf 1+e^{-8At},
 \qquad \mathbf 1=(1,1,1)^{\mathsf T}.
\end{equation}
As $h\downarrow0$ with $q\le h$,
\[
 A\tau_\theta(2)\longrightarrow
 -\tfrac14\log(2\theta^{1/4}-1),\qquad
 \frac{\tau_\theta(3)}{\tau_\theta(2)}=\Theta_\theta(B/H).
\]
\end{proposition}

\begin{proof}
Take a horizontal twist. The two parallel horizontal bonds between
the same sites have opposite signs and equal rates. Their off-diagonal
entries cancel. From the vacuum the remaining signed mass is confined
to the vacuum, the two vertical pairs and the full syndrome. Grouping
the two vertical pairs gives the subgenerator $M$ acting on row vectors.
Indeed, from either vertical pair the two occupied vertical bonds
remove the pair at total rate $2B$, the other two create the full
syndrome at rate $2A$, and the four horizontal hops contribute only
to the diagonal. The two rows thus have the same sums over the
three groups, namely $(2B,-2A-2B-4H,2A)$. The vacuum and full
syndrome rows give $(-8A,4A,0)$ and $(0,4B,-8B)$, respectively.
The killing rates are therefore $4A$, $4H$ and $4B$.
All surviving off-diagonal entries are positive. The vertical twist
is a rotation, and the double twist leaves only the vacuum mass
$e^{-8At}$~\cite[Remark~7.3]{ZM}. Hence at each syndrome the zero raw
label maximizes the Fourier sum, giving~\eqref{eq:three} by~\eqref{eq:decode}.
For each twist, we form the signed generator on the eight even
syndromes and check the row sums and cancellations for all states
reachable from the vacuum. By linearity, it suffices to compare
the coefficients of $A$, $H$ and $B$ separately.

For a single twist the two pairs of horizontal parallel bonds incident
to the vacuum contribute at least $4/h$ to $C_\chi$. Set the vertical
pair values to one and all other nonvacuum values to zero. The trial
energy is at most $4/h+O(1)$, uniformly since $a\le1$. The double
twist has capacity $8/h$ exactly. Substitute $x=hy$ into
\eqref{eq:vac}. For each fixed $y>0$ this gives
$F_2(y/A)\to(1+e^{-4y})^4/16$. Inverting the strictly decreasing
limit yields the first assertion. The side-three bound follows from
\eqref{eq:needed} and the uniform lower bound on $Hq\tau_\theta(3)$,
since $Hq=Ah$.
\end{proof}

\section{Selection of the optimal side length}\label{sec:selection}
Write $h=H/B$ and $a=A/H$ for the two ratios, using the same letters for their limiting
values when discussing limiting capacities. The admissible limit set is the union of the
two coordinate segments $ha=0$, $0\le h,a\le1$. Denote the limiting single- and
double-twist capacities by $U_L,V_L$, respectively, and write
\[
 S_L(x)=2e^{-U_L x}+e^{-V_L x},\qquad z_\theta=4\sqrt{\theta}-1.
\]
A capacity of infinity gives a zero exponential at $x>0$. The limiting scaled lifetime is
the positive solution of $S_L(x)=z_\theta$, with value zero if both capacities are
infinite.

\paragraph{Reduction to two candidates.}
We first compute the two capacities at sides two and three and determine
which of the two limiting lifetimes is larger. Section~\ref{sec:certificate}
then proves that $U_L>U_3$ and $V_L>V_3$ for every $L\ge4$ on both
limiting axes. By the tightness argument of Section~\ref{sec:capacity},
these fixed-size inequalities suffice to settle the optimization.

\subsection{Small-side capacities and their ordering}\label{sec:small}
When $h=0$, side two has zero limiting scaled lifetime and side three wins. For $h>0$ one has $a=0$ and
\begin{align*}
 U_2&=4/h+8/(1+2h),&V_2&=8/h,\\
 U_3&=72(1+5h)/(1+10h+20h^2),&V_3&=360/(3+20h).
\end{align*}
For side two, in a single twist the horizontal and diagonal pairs have potential zero,
while vertical pairs have potential $1/(1+2h)$. In a double twist all pair potentials
vanish. These values solve the signed harmonic equations including the parallel edges. For
side three write $u,v,w$ for horizontal, vertical and diagonal displacement potentials as
defined below. With a horizontal twist and vertical twist indicator $e\in\{0,1\}$, the
motion energy divided by nine is
\[
 4u^2+4ev^2+4(u-w)^2+4(v-w)^2+8(1+e)w^2.
\]
Indeed on the displacement torus the axial wrap pairs give the first two terms, the eight
steps between axial and diagonal sites the next two, and the two pairs of diagonal wrap
steps in each direction the last term. Add $[(1-u)^2+(1-v)^2]/h$ for the vacuum. Setting
the derivatives to zero gives $w=(u+v)/(4+2e)$. The minimizing triples for one and two
twists respectively are
\[
 \frac{(1+4h,1+8h,(1+6h)/2)}{1+10h+20h^2},\qquad
 \frac{(3,3,1)}{3+20h}.
\]
The boundary flux $9(2-u-v)/h$ yields the stated capacities.

On the other axis, $h=0$, the constraints impose $u=v=1$. The four-defect stars add
$a(60+132w^2)$ for one twist and $60a(1+w)^2$ for two twists, in the original
normalization. Here is a direct count. Let $t=-1$ and $\nu=(-1)^e$ denote the horizontal
and vertical period signs, respectively. Classify four-point sets by row and column
multiplicities, suppressing zeros. For each set sum the squared deviations of the signed
complementary-pair values from their mean, as in the star formula below. Coordinates in the
following examples use lifts $-1,0,1$. Changing the common gauge changes no squared
deviations.
\begin{itemize}
\item For type $(31,211)$ choose the full row, singleton row and singleton column, giving
18 sets. With points $(0,0),(1,0),(-1,0),(0,1)$ the list is $w,w,t,t$, giving $(w-t)^2$.
Transpose for another 18 with $\nu$ replacing $t$.
\item For type $(22,211)$ choose two rows, the repeated column and a bijection to the two
remaining columns, giving 18 sets. For $(0,0),(1,0),(0,1),(-1,1)$ the list is $1,1,tw$,
giving $2(1-tw)^2/3$. Include also the 18 transposes.
\item The nine $(22,22)$ rectangles contribute zero. For $(211,211)$ choose the repeated
row and column. If their intersection is present, the other point on each can be chosen in
two ways and the last site is forced. The resulting 36 sets have lists equivalent to $\nu
w,tw$, as for $(0,0),(1,0),(0,1),(-1,-1)$. If the intersection is absent, the two disjoint
edges give equal values in all nine sets.
\end{itemize}
These $126$ sets exhaust the possibilities. The sum is
$30[(w-t)^2+(w-\nu)^2]+18(t-\nu)^2w^2$, giving the stated contributions after
multiplication by $a$. The minimizing diagonal potentials are
$w=6/(12+11a)$ for a single twist and $w=(6-5a)/(18+5a)$ for a
double twist. Substitution gives
\[
 U_3(0,a)=\frac{72+159a+55a^2}{1+11a/12},\qquad
 V_3(0,a)=\frac{120+140a}{1+5a/18}.
\]
The star energies are quadratic in $w$, so evaluating them at
$w=-1,0,1$ suffices to check the count. Their effect on the leading
lifetime can be quantified even when the optimal side stays the same.

\begin{corollary}[Effect of the four-defect layer]\label{cor:penalty}
Let $X_{\rm pair}$ denote the scaled lifetime predicted at side three
by discarding four-defect states in the $h\to0$ network. For every
fixed $\theta\in(1/16,1)$, along the path $H=A$,
\begin{equation}\label{eq:penalty}
 \frac{69}{143}
 <\frac{\displaystyle\lim_{q\downarrow0}Hq\sup_{L\ge2}\tau_\theta(L)}
          {X_{\rm pair}}
 <\frac{23}{39}.
\end{equation}
\end{corollary}
\begin{proof}
Deleting the four-defect stars sets $a=0$ in the limiting network.
This gives $(U_3,V_3)=(72,120)$. The actual path has $a=1$, for which
the two exponents are $(3432/23,4680/23)$. Dividing by the corresponding
truncated rates gives $143/69$ and $39/23$, respectively. Both exponential
terms in $S_3$ have strictly positive weights. Evaluating the true
$S_3$ at $69X_{\rm pair}/143$ and $23X_{\rm pair}/39$ therefore
brackets $z_\theta$ strictly. The size comparison of
Section~\ref{sec:certificate} selects side three on this axis.
\end{proof}

Thus the two-defect prediction overestimates the leading lifetime
by a factor strictly between $39/23$ and $143/69$. The four-defect
layer has equilibrium weight of order $q^2$, yet its incoming
conductances remain of order one on this path.

\paragraph{Comparison on the positive hopping axis.}

Let $p$ and $r$ be the unique positive roots of
\[
 P(t)=1-4t-66t^2-100t^3,\qquad
 Q(t)=6+19t-458t^2-2500t^3-3000t^4.
\]
Descartes' rule and rational endpoint substitution give $0.091759<p<0.091760$ and
$0.103170<r<0.103171$. Put $d_2=1+2h$,
$d_3=1+10h+20h^2$ and $g_3=3+20h$. Clearing the positive denominators gives
\[
 U_2-U_3=\frac{4P(h)}{h d_2 d_3},\quad
 V_2-V_3=\frac{8(3-25h)}{h g_3},\quad
 2(U_2-U_3)+V_2-V_3=\frac{8Q(h)}{h d_2 d_3 g_3}.
\]
The gaps $V_2-U_2=4/(h d_2)$ and $V_3-U_3=72(2+15h)/(d_3 g_3)$ are positive.
Thus for $0<h\le p$ side three wins, and for $h\ge3/25$ side two wins.
For $p<h<3/25$, we have $U_2<U_3<V_3<V_2$ and
\[
 (S_2(x)-S_3(x))/x=2\int_{U_2}^{U_3}e^{-tx}\,dt-\int_{V_3}^{V_2}e^{-tx}\,dt.
\]
The ratio of the first integral (including its factor of two) to the second is strictly
increasing to infinity (differentiate its logarithm and compare the two weighted mean
rates). Its value at zero is at least one precisely for $h\ge r$. Hence side two wins for
all $h\ge r$, including equality. In the remaining interval $p<h<r$ there is exactly one
positive crossing $x_c$. Define $\theta_c=(1+S_2(x_c))^2/16$. Side three wins for
$\theta>\theta_c$ and side two for $\theta<\theta_c$. A strict winner is eventually the
unique maximizer along the given rate path. At equality only the leading scaled lifetimes
tie.

\subsection{An analytic comparison for all larger sizes}\label{sec:certificate}
For $L\ge3$ put the seam at the coordinate wrap. Lift each defect to $\mathbb Z^2$,
multiplying a potential by $-1$ whenever a lift is changed by a period in a twisted
direction, independently for each defect. More explicitly, the lifted value equals the
value on canonical representatives times the product of the period signs of all lifted
points. An update across an edge in the lift now has no sign, because the wrap sign is
exactly the change of lift. For creation use adjacent lifts of the two new defects.
Simultaneous translations modulo $L$ and coordinate reflections preserve the resulting
quadratic energy and the vacuum value. A full-period translation changes an even number of
signs. Averaging over these symmetries cannot increase energy. Consequently on the
two-defect layer one may use an even potential $g(y-x)$, even separately in both
coordinates and antiperiodic exactly in the twisted directions. At a twisted half-period
the potential is zero. The four-defect variables may be minimized independently before
averaging. Each star with incident signed values $v_1,\ldots,v_s$ contributes
$(a/s)\sum_{i<j}(v_i-v_j)^2$ for $s>0$.

In displacement variables the motion energy is $L^2$ times the sum of squared lifted
differences along positive unit steps not incident to the origin of the displacement torus.
Indeed passing to ordered pairs doubles the sum, and moving either of the two particles
gives identical sums. The vacuum contribution is $(L^2/h)\sum_{i=1}^2(1-g(e_i))^2$,
interpreted as a constraint when $h=0$. For the rest of this subsection,
take $L\ge4$ and use a symmetry-averaged minimizer with the four-defect
variables eliminated. We give the path and star contributions in units
of $L^2$ and restore this factor in the bounds on the capacities.

\paragraph{The hopping axis.}
Set $a=0$ and write
\[
 u=g(1,0),\quad v=g(0,1),\quad w=g(1,1),\quad
 t_L=\frac4{L-2},\qquad P_h=\frac{(1-u)^2+(1-v)^2}{h}.
\]
At $h=0$, $P_0$ is zero for $u=v=1$ and infinite otherwise.
By Cauchy--Schwarz a path of $n$ edges with end values $z,-z$ costs
at least $4z^2/n$.

For a horizontal twist take the segments from $x=1$ to $x=L-1$
in the rows $y=0,\pm1$. Their endpoint values are $u,-u$ in the middle
row and $w,-w$ in the other two. Add the four vertical edges from
$(\pm1,0)$ to the corners $(\pm1,\pm1)$ and the four horizontal edges
from $(0,\pm1)$ to the same corners. All these edges are distinct and
lie outside the segments. Thus
\[
 U_L(h,0)\ge L^2\min_{u,v,w}
 \big\{t_L(u^2+2w^2)+4(w-u)^2+4(w-v)^2+P_h\big\}.
\]
Since $L^2t_L$ and $L^2$ are nondecreasing for $L\ge4$, we can set
$L=4$ on the right before minimizing. The stationarity equations give
$3w=u+v$, $(1+6h)u=1+4hw$ and $(1+4h)v=1+4hw$. Substitution yields
\[
 U_L(h,0)\ge\frac{32(32h+7)}{(2h+1)(16h+3)}
 >\frac{72(1+5h)}{1+10h+20h^2}=U_3(h,0).
\]
The difference has positive numerator $8(1120h^3+562h^2+75h+1)$.

For two twists retain the middle segment and the two full horizontal
rows $y=\pm1$ starting at $x=0$. They cost at least $t_Lu^2+8v^2/L$.
The transposed construction uses only vertical edges. Again taking
$L=4$ before minimization gives
\[
 V_L(h,0)\ge L^2\min_{u,v}\big\{(t_L+8/L)(u^2+v^2)+P_h\big\}
 \ge\frac{128}{1+4h}>\frac{360}{3+20h}=V_3(h,0).
\]
In particular $U_L(0,0)\ge224/3$ and $V_L(0,0)\ge128$.

\paragraph{Four-defect stars on the $a$ axis.}
Now $h=0$ and $u=v=1$. Each capacity is concave in $a$ as an infimum
of affine functions on a fixed feasible set. It remains to bound the
endpoint $a=1$ and interpolate.

Put $r_1=g(2,1)$ and $r_2=g(1,2)$. Consider paths consisting of two
positive horizontal steps and one vertical step of either sign, in any
order. The four visited sites induce exactly the three path edges.
Indeed, the possible displacements over two or three steps are
$(2,0)$, $(1,\pm1)$ and $(2,\pm1)$, none a nearest-neighbor vector
modulo $L\ge4$. The induced path determines the order up to reversal,
and only one orientation has positive horizontal steps. Thus the $L^2$
starting sites, three step orders and two vertical signs give $6L^2$
distinct sets. Their transposes form a disjoint family with two vertical
edges per path.

In consecutive lifts, removal of an end edge leaves an adjacent pair,
whereas removal of the middle edge leaves the endpoints. The signed
values are therefore $1,1,r_1$ up to a common sign. The sum of squared
deviations from their mean is $2(1-r_1)^2/3$. Including the transposes,
these stars contribute $4(1-r_1)^2+4(1-r_2)^2$ in units of $L^2$.

\paragraph{Sides at least five.}
For a horizontal twist the middle segment costs at least $4/(L-2)$.
In each row $y=\pm1$, the two segments from $x=0$ to $x=\pm2$ cost at
least $(1-r_1)^2$ together. The remaining $L-4$ steps join $r_1$ to
$g(L-2,\pm1)=-r_1$. Adding the first family of stars to these two rows
gives
\[
 6(1-r_1)^2+\frac{8r_1^2}{L-4}\ge\frac{24}{3L-8}.
\]
For one twist, also take the segments from $x=1$ to $x=L-1$ in the
distinct rows $y=\pm2$. With the second family of stars they cost at
least $8r_2^2/(L-2)+4(1-r_2)^2\ge8/L$. For two twists, use the second
family with the transposed middle and adjacent rows instead. The
horizontal and vertical motion edges are disjoint. Restoring $L^2$ yields
\[
 \begin{aligned}
 U_L(0,1)&\ge L^2\left(\frac4{L-2}+\frac{24}{3L-8}+\frac8L\right)
 \ge\frac{476}{3},\\
 V_L(0,1)&\ge 2L^2\left(\frac4{L-2}+\frac{24}{3L-8}\right)
 \ge\frac{712}{3}.
 \end{aligned}
\]
Here $4L^2/(L-2)\ge100/3$ by monotonicity and $24L^2/(3L-8)\ge256/3$ by $(3L-16)^2\ge0$.

\paragraph{Side four and interpolation.}
At $L=4$, a horizontal twist forces $r_1=0$ by evenness and
antiperiodicity. The first family thus adds $64$ in the original
units. Each full horizontal row gives a four-cycle, distinct from
the induced paths. Its four inputs alternate between $1$ and $-1$,
since the product of the signs of opposite edges is negative for
the pair containing the seam and positive for the other pair.
The four cycles add $16$ in total. Applying this in each twisted
direction and using the motion bounds at $a=0$ gives
$U_4(0,1)\ge224/3+80$ and $V_4(0,1)\ge128+160$.

Interpolating by concavity, $C_L(0,a)\ge(1-a)C_L(0,0)+aC_L(0,1)$ for $C=U,V$. Thus for $L\ge4$
\[
 U_L(0,a)\ge\frac{224}{3}+80a>U_3(0,a),\qquad
 V_L(0,a)\ge128+\frac{328}{3}a>V_3(0,a).
\]
Multiplying the first strict gap by $3(12+11a)$ gives
$660a^2-380a+96>0$. For the second, the tangent at zero gives
$V_3(0,a)\le120+320a/3$.

On either axis $S_L(x)<S_3(x)$ for $x>0$, so $X_L<X_3$ for each $L\ge4$.
If maximizers $L\ge4$ occurred along $q\downarrow0$, \eqref{eq:needed}
and the side-three lower bound would yield a subsequence with constant
$L$ and convergent ratios. Its limiting roots would satisfy $X_L\ge X_3$,
a contradiction. This proves Theorem~\ref{thm:main}.

\subsection{Transversality of the limiting crossing}
For any fixed threshold there is exactly one limiting scaled-lifetime crossing ratio
$h_\theta\in(p,r)$. Moreover both eventual winners are possible along paths with this same
limiting ratio. To see this, use time $y=x/h$ and denote the positive limiting lifetime
roots in this variable by $Y_i=X_i/h$ for $i=2,3$. For the two rates $k=hU_i,hV_i$,
implicit differentiation of $2e^{-hU_iY_i}+e^{-hV_iY_i}=z_\theta$ gives $-(\log Y_i)'$ as a
weighted mean of $k'/k$ with weights proportional to the multiplicity times $k e^{-kY_i}$.
For side two these derivatives are $2/[(1+2h)(1+4h)]$ and zero. For side three they are
\[
 \frac{1+10h+30h^2}{h(1+5h)(1+10h+20h^2)},\qquad \frac{3}{h(3+20h)}.
\]
Both exceed two on $[p,r]$. Bounding the first numerator below by one and substituting
$11/100$ for $h$ in the denominators already gives lower bounds greater than two. Thus
$\log(X_2/X_3)$ has strictly positive derivative there. The opposite strict signs at the
endpoints give the assertion of uniqueness.

To plot Figure~\ref{fig:size}(B), fix the common time $x>0$, solve
$S_2(x,h)=S_3(x,h)$ by bisection in $h$ and recover
$\theta=(1+S_2(x,h))^2/16$. At fixed $\theta$, differentiating
$S_L(X_L(h),h)=z_\theta$ gives the slope
$X_L'(h)=-S_{L,h}(X_L,h)/S_{L,x}(X_L,h)$ used in Section~\ref{sec:window}.

Uniformly for $h\in[p,r]$ the finite-$q$ scaled lifetimes for sides two and three differ
from $X_i(h,0)$ by $O_\theta(q)$. Indeed, dropping the four-defect stars in the truncated
problem costs at most a fixed multiple of $a=q/h=O(q)$ by clipping. Equation~\eqref{eq:vac}
then gives an $O(q)$ error on a common compact time interval around the limiting roots. The
limiting slope in time is strictly negative and bounded away from zero there by
compactness, so monotonicity brackets the actual roots to this accuracy. At the crossing
the derivative of $X_2-X_3$ is positive. Consequently $h(q)=h_\theta+\sqrt q$ eventually
selects side two, whereas $h(q)=h_\theta-\sqrt q$ selects side three. More generally the
sign at the given $q$ determines the winner whenever $|h(q)-h_\theta|/q\to\infty$ and
$h(q)\to h_\theta$. To resolve offsets of order $q$ we now retain the first correction to
the entire readout distribution.

\section{The finite-temperature transition window}\label{sec:window}
The limiting crossing is transverse, but a uniform error in the fidelity alone cannot
exclude multiple nearby crossings. We expand the optimal readout, then control the error in
slope without assuming that the optimal decoder varies smoothly. Throughout this section
$L=2,3$, and the threshold is fixed before taking $q$ small.

\begin{theorem}[Displaced boundary]\label{thm:window}
For all sufficiently small $q>0$ there is exactly one $h_*(q)\in[q,1]$ at which the two
lifetimes agree. Below it side three is uniquely optimal. Above it side two is uniquely
optimal. At equality both and only these sides maximize. With $D=X_2-X_3$ on the positive
$h$ axis,
\begin{equation}\label{eq:shift}
 h_*(q)=h_\theta+c_\theta q+O_\theta(q^2),\qquad
 c_\theta=\frac{B_3(h_\theta)-B_2(h_\theta)}{D'(h_\theta)}.
\end{equation}
The functions $B_i$ are given in \eqref{eq:Bi}. The continuous coefficient $c_\theta$ is
negative for thresholds sufficiently close to $1/16$ and positive for thresholds
sufficiently close to one.
\end{theorem}
Thus on $h=h_\theta+\gamma q+o(q)$ the larger value $\gamma>c_\theta$ selects side two and
the smaller selects side three. In particular, the constant path $h=h_\theta$ selects
different sizes at the two ends of the threshold range. Here the threshold is fixed. The
expansion does not assert a joint limit in $q$ and $\theta$.

\subsection{The slow mode and its normalization}
Use units $B=1$, so physical rates are $(q,h,1)$ and $x=hqt$. Work on a compact interval of
positive $h$ containing $[p,r]$ in its interior. For each nontrivial twist let $-hq\lambda$
be the eigenvalue of the signed backward generator close to zero. At $q=0$ the vacuum is
absorbing. From any nonempty even syndrome, a closest pair can be brought together and
removed, and this can be repeated. The killed nonvacuum semigroup is therefore transient,
also for a twist by entrywise domination in absolute value. Zero is simple and the
remaining spectrum is uniformly in a left half-plane by compactness.

The isolated spectral projection is analytic in $(q,h)$ by the finite matrix resolvent
formula. Normalize its right eigenfunction $f$ by $f(0)=1$. The quantity $\lambda$ extends
analytically since the unscaled eigenvalue vanishes at $q=0$ for every $h$. Detailed
balance gives the signed mass at syndrome $s$ from the vacuum:
\[
 v_s=\frac{q^{|s|/2}f(s)}{\sum_u q^{|u|/2}f(u)^2}e^{-\lambda x}+O(e^{-\delta/q}).
\]
Fix $0<x_0\le x\le x_1$ and $0<h_0\le h\le h_1$ in the indicated
range. Enclose the fast spectrum by a fixed contour in
$\operatorname{Re} z\le-\gamma$ for some $\gamma>0$. The resolvent and its
first $h$ derivative are uniformly bounded on the contour. Since
$t=x/(hq)$, differentiating the contour integral bounds the fast remainder
and its first $h,x$ derivatives by
\[
 C_0 q^{-1}\exp[-\gamma x_0/(h_1q)] .
\]
This is $O(e^{-\delta/q})$ after reducing $\delta>0$. The argument
does not require an inverse Gibbs weight at $q=0$.

Write $P_s=f(s)|_{q=0}$ on pairs. These are the signed displacement potentials of
Section~\ref{sec:selection}, since at zero creation rate the pair equation is harmonic with
vacuum pinned. For each twist put
\[
 C=U_L\ \text{or}\ V_L,\qquad M=\sum_{|s|=2}|P_s|,\quad N=\sum_{|s|=2}P_s^2.
\]
Let $K$ be the following energy, counting each undirected physical update once, with $s$ a
four-defect configuration and $t=s^e$:
\begin{equation}\label{eq:K}
 K=\min_z\left\{\frac1h\sum_{4\to2}(z_s-\sigma_e P_t)^2+
 \sum_{4\leftrightarrow4}(z_s-\sigma_e z_t)^2\right\}.
\end{equation}
The zero-creation four-defect equation gives precisely its minimizer, unique by transience.
In contrast to the degenerate axis of Section~\ref{sec:selection}, motion within the
four-defect layer must now be kept. Evaluate the signed Rayleigh quotient on $f$. The
vacuum and pair energy has zero first variation at $P$ since the vacuum is pinned.
Four-defect edges in \eqref{eq:K} carry an overall factor $q$ and all remaining edges have
weight $O(q^2)$. The denominator is $1+qN+O(q^2)$. Hence
\[
 \lambda=C+q(K-CN)+O(q^2).
\]

The vacuum row gives a second way to compute this coefficient.
At fixed $h$, write $Q_\chi=Q_0+qQ_1$ and
$f=f_0+qf_1+O(q^2)$, with $f_0(0)=1$ and $f_1(0)=0$.
Since the vacuum row of $Q_0$ vanishes,
$Q_\chi f=-hq\lambda f$ gives $\lambda=-(Q_1f)(0)/h$.
Comparing coefficients in the full equation and in this row yields
\[
 \begin{aligned}
 Q_0f_0&=0,                   & C&=-\frac{(Q_1 f_0)(0)}{h},\\
 Q_0f_1&=-(Q_1+hCI)f_0,       & \partial_q\lambda(0,h)&=-\frac{(Q_1 f_1)(0)}{h}.
 \end{aligned}
\]
Transience makes the nonvacuum block of $Q_0$ invertible. Thus two
successive linear solves determine $K-CN=\partial_q\lambda(0,h)$
without evaluating the four-defect minimum~\eqref{eq:K}.

\subsection{Why the terminal decoder matters}
Put $G_L=4\sqrt{F_L(x/(Hq))}-1$. The trivial character contributes exactly one before
subtraction, summed over all syndromes. For each syndrome the remaining contribution is the
maximum over labels of the sum of three signed masses multiplied by their character values.
At the vacuum the zero label wins strictly on our compact set. For pairs on side three,
choose the shortest lift in each coordinate. Both single twists and the double twist have
positive displacement magnitudes there. The three gauge signs are the character values of
the same wrap label. On side two at most one pair character is nonzero at leading order.
Thus the maximum at leading pair order is the sum of absolute values in these cases, not a
general identity for arbitrary syndromes. Higher layers have total mass $O(q^2)$. Expanding
gives
\begin{align*}
 G_L&=S_L+qT_L+O(q^2),\\
 T_L(x,h)&=\sum_{\chi\ne1}e^{-Cx}\{M-N+x(CN-K)\}.
\end{align*}
Each summand uses its own twist data. The term $M$ comes from actually decoding nonvacuum
readouts. The term $-N$ is the vacuum projection correction.

Let $X_{L,q}=Hq\tau_\theta(L)$. Since $S_{L,x}$ is strictly negative around the limiting
roots, the expansion and monotonicity give
\begin{equation}\label{eq:Bi}
 X_{L,q}=X_L+q B_L+O_\theta(q^2),\qquad
 B_L(h)=\frac{T_L(X_L,h)}{\sum_{\chi\ne1} C e^{-C X_L}}.
\end{equation}
To see uniqueness, $R_L=G_L-S_L$ has supremum and Lipschitz constant $O(q)$ in $(x,h)$ near
the crossing. Indeed the vacuum difference has this bound by analyticity and the fast-mode
estimate. In the nontrivial Fourier sum, every nonvacuum label score and its derivatives
are $O(q)$, and finite maxima preserve the Lipschitz bound. Thus $G_L$ decreases in $x$
with slope bounded away from zero in the difference-quotient sense. Its local root is
uniformly Lipschitz in $h$. Now
\[
 X_{L,q}-X_L=\frac{-R_L(X_{L,q},h)}{\int_0^1 S_{L,x}(X_L+t(X_{L,q}-X_L),h)\,dt}
\]
has Lipschitz constant $O(q)$ as well. Indeed the numerator has this
bound in both norm and Lipschitz constant, while the denominator is
uniformly Lipschitz and bounded away from zero.
Write $D_q=X_{2,q}-X_{3,q}$. Since $D'(h_\theta)>0$, choose a fixed
neighborhood of $h_\theta$ on which $D'\ge d_0>0$. For any $h'<h''$
in this neighborhood and sufficiently small $q$,
\[
 D_q(h'')-D_q(h')
 \ge (d_0-C_\theta q)(h''-h')>0 .
\]
Outside this neighborhood the signs persist by subsequence compactness
and Section~\ref{sec:selection}, including limits with $h=0$.
Continuity gives exactly one crossing. Substitution into \eqref{eq:Bi} proves
\eqref{eq:shift}, using smoothness of $B_L$ (the pair sign patterns are fixed).

\subsection{The displacement changes sign}
At the crossing write $x=X_2=X_3$. As $\theta\uparrow1$, $x\to0$ and $h_\theta\to r$ by the
linear term of $S_2-S_3$ at zero. As $\theta\downarrow1/16$, $x\to\infty$ and $h_\theta\to
p$ by the slowest exponent. These limits follow uniformly on $[p,r]$ since both gaps
$V_i-U_i$ are bounded below there.

On side two put $d=(1+2h)^{-1}$. For a single twist, the four
removals along vertical bonds give input $d$ to the sole four-defect
variable and the other four give zero. Thus
\[
 K=\frac1h\min_z\{4(z-d)^2+4z^2\}=\frac{2d^2}h,
 \qquad z_{\min}=d/2,\quad M=2d,\quad N=2d^2.
\]
A double twist gives zero for all three quantities. We take the
limit $x\downarrow0$ in the coefficient formula \eqref{eq:Bi} only
after expanding at each fixed threshold. This avoids evaluating
the slow-mode approximation at physical time zero. Since
$2(M-N)=4d(1-d)\le1$, this gives $B_2\le1/(2U_2+V_2)<1/150$ at $r$. On side three the
single-twist diagonal potential satisfies $1/3<w<2/5$ there. The eighteen diagonal pairs
alone give $M-N\ge4$ per single twist, so $B_3\ge8/(2U_3+V_3)>8/200$. This proves the
positive sign near one.

For large $x$, $B_i/x$ tends to $N-K/U_i$ for a single twist at $p$. This is positive on
side two. On side three we certify $K>U_3N$ as follows. Set $l=917/10000$ and $b_*=23/250$,
so $l<p<b_*$. The three single-twist pair amplitudes $u,v,w$ of
Section~\ref{sec:selection} decrease on this interval, each varying by
less than $1/1000$. Substitution at $l$ gives $U_3<51$ and
$N=9(u^2+v^2)+18w^2<13$.

\paragraph{A seven-variable bound for the four-defect energy.}
Fix $h=b_*$ and a horizontal twist. Then
$(u,v,w)=(4275,5425,2425)/6529$. In canonical coordinates $0,1,2$,
the signed pair value is $u$, $v$ or $w$ for a horizontal, vertical
or diagonal pair, respectively, multiplied by $-1$ if the two
horizontal coordinates differ by two.

The $\binom94=126$ four-defect sets fall into seven orbits under
translations and coordinate reflections. For
$\gamma(x,y)=(\epsilon x+c,\eta y+d)\bmod 3$, with
$\epsilon,\eta=\pm1$ and $c,d\in\{0,1,2\}$, put
\[
 \alpha_\gamma(s)=
 (-1)^{\sum_{(x,y)\in s}\lfloor(\epsilon x+c)/3\rfloor}.
\]
By the lift convention of Section~\ref{sec:certificate}, this signed
permutation preserves the energy~\eqref{eq:K}. The unique minimizer
therefore satisfies $z_{\gamma s}=\alpha_\gamma(s)z_s$.
The sign is independent of the map taking a representative to a given
image. Indeed, a symmetry fixing a set and having $\epsilon=1$ must
have $c=0$, since a nonzero horizontal shift would force equal counts
in all three columns. For $\epsilon=-1$ the two exchanged columns
have equal counts and equal period signs. The fixed column contains
an even number of points, so the total sign is again positive.

Table~\ref{tab:orbits} lists one representative $s_i$ for each of the
seven orbits. We write $s_i$ as three binary rows in increasing $y$,
each read in the order $x=0,1,2$. In the reduced energy, each orbit
has weight equal to its size $m_i$. The removal count $d_i$ and the signed sum
$\beta_i=\sum_{e:\,|s_i^e|=2}\sigma_e P_{s_i^e}$ determine the
quadratic and linear removal terms, respectively.

\begin{table}[!htb]
\centering
\setlength{\abovecaptionskip}{3pt}
\setlength{\belowcaptionskip}{9pt}
\caption{Orbit representatives and coefficients for the seven-dimensional reduction at $L=3$.}
\label{tab:orbits}
\definecolor{testdigits}{HTML}{963D16}
\newcommand{\sitebit}[1]{\ifnum#1=1\relax\textcolor{testdigits}{\textbf{1}}\else0\fi}
\newcommand{\bitrow}[3]{\sitebit{#1}\sitebit{#2}\sitebit{#3}}
\newcommand{\configuration}[3]{\texttt{\bitrow#1/\bitrow#2/\bitrow#3}}
\small\centering
\renewcommand{\arraystretch}{1.16}
\setlength{\tabcolsep}{22pt}
\begin{tabular*}{0.90\linewidth}{@{\extracolsep{\fill}\hspace{\tabcolsep}}ccccc}
\toprule
$i$ & $s_i$ & $m_i$ & $d_i$ & $\beta_i$ \\
\midrule
$1$ & \configuration{111}{100}{000} & $18$ & $4$ & $u+v-2w$ \\
$2$ & \configuration{110}{100}{100} & $18$ & $4$ & $u+v+2w$ \\
$3$ & \configuration{011}{110}{000} & $18$ & $3$ & $2u-w$ \\
$4$ & \configuration{110}{010}{100} & $18$ & $3$ & $2v+w$ \\
$5$ & \configuration{110}{110}{000} & $9$ & $4$ & $2u+2v$ \\
$6$ & \configuration{011}{100}{100} & $9$ & $2$ & $u+v$ \\
$7$ & \configuration{101}{010}{100} & $36$ & $2$ & $0$ \\
\bottomrule
\end{tabular*}\par
\vspace{-4pt}
\end{table}

The symmetries realize all six permutations of each coordinate independently.
The first five representatives have distinct pairs of sorted row and column
counts. For the last two, both counts are $(2,1,1)$. The repeated row and
column meet at a vacant site in $s_6$ and an occupied site in $s_7$.
The count in Section~\ref{sec:small} gives the displayed multiplicities,
with $\sum_i m_i=126$ and $\sum_i m_i d_i=378$.
Each configuration in orbit $i$ has $16-2d_i$ possible motions,
since each removal uses two of the sixteen incident bond ends.

For every motion from $s_i$ to $\gamma s_j$, add
$\sigma_e\alpha_\gamma(s_j)$ to $\mathsf A_{ij}$. For example,
the three motions from $s_1$ into its own orbit have signs $+,-,-$,
and the other five give two negative contributions to orbit 3,
one positive to orbit 6 and two positive to orbit 7. This gives
\[
 \setlength{\arraycolsep}{5.5pt}
 \mathsf A =
 \left(\begin{array}{@{\;}*{7}{r}@{\;}}
 -1&0&-2&\phantom{-}0&0&1&2\\
 0&1&0&2&0&-1&-2\\
 -2&0&-2&0&-2&0&-4\\
 0&2&0&2&2&0&4\\
 0&0&-4&4&0&0&0\\
 2&-2&0&0&0&0&0\\
 1&-1&-2&2&0&0&0
 \end{array}\right),
 \qquad
 \begin{array}{@{}r@{}l@{}}
 \mathsf W&{}=\operatorname{diag}(m_i),\\[\normalbaselineskip]
 \mathsf W\mathsf A&{}=\mathsf A^{\mathsf T}\mathsf W,\\[\normalbaselineskip]
 \mathsf D&{}=\operatorname{diag}\big(d_i+h(16-2d_i)\big)-h\mathsf A.
 \end{array}
\]
Extend a vector $y\in\mathbb R^7$ by $z_{\gamma s_i}=\alpha_\gamma(s_i)y_i$.
Of the 18 bonds, $18-(8-1)=11$ are disjoint from an adjacent pair
and $18-8=10$ from a diagonal pair. Summing over the nine horizontal, nine
vertical and eighteen diagonal pairs gives the constant term
$C_0=99(u^2+v^2)+180w^2$ in $h$ times the energy. With
$\boldsymbol\beta=(\beta_i)_{i=1}^7$, equation~\eqref{eq:K} becomes
\[
 K=\min_{y\in\mathbb R^7} E(y),\qquad
 E(y)=\frac{C_0-2\boldsymbol\beta^{\mathsf T}\mathsf W y+
 y^{\mathsf T}\mathsf W\mathsf D y}{h}.
\]
The motion form is nonnegative and $d_i\ge2$, so
$\mathsf W\mathsf D\succeq2\mathsf W$. The minimizer solves
$\mathsf D y=\boldsymbol\beta$. For any trial vector $y$, completing
the square with residual $r_y=\mathsf D y-\boldsymbol\beta$ gives
\[
 K=E(y)-\frac{r_y^{\mathsf T}\mathsf W\mathsf D^{-1}r_y}{h}
 \ge E(y)-\frac{r_y^{\mathsf T}\mathsf W r_y}{2h}.
\]
At $y=(16,49,19,60,66,46,1)^{\mathsf T}/100$, rational substitution
gives $E(y)>703.179$ and $r_y^{\mathsf T}\mathsf W r_y/(2h)<0.123$.
Thus $K(b_*)>703.056>703$.

\begin{figure}[tb]
\centering\includegraphics[width=\linewidth]{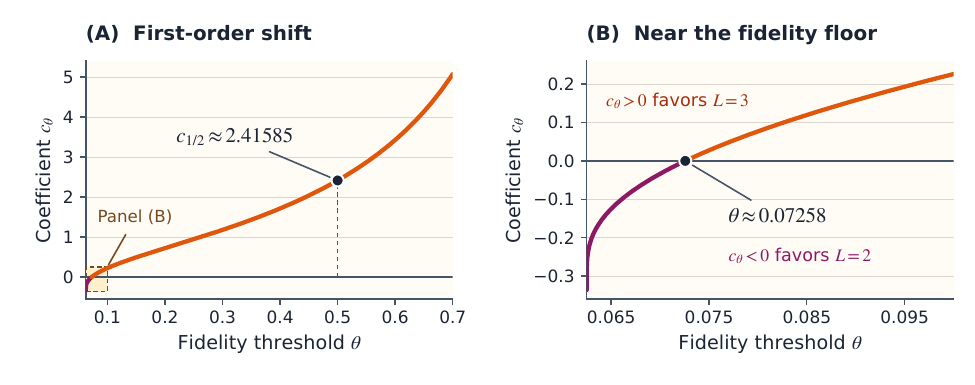}
\caption{\textbf{Which side gains at positive temperature?} (A) Linear coefficient
$c_\theta$ in \eqref{eq:shift} over part of the threshold range. (B) Magnification near
$1/16$. Numerical evaluation gives a zero near $\theta=0.07258$, $h_\theta=0.09422$. The
endpoint signs follow from the proof in the text.}\label{fig:shift}
\end{figure}

\paragraph{Transport to the limiting endpoint.}
To bound $K(p)$, first decrease the weight $1/p$ to $1/b_*$,
keeping the pair values at $p$. With this weight fixed, the square
root of the minimum is a distance to a linear subspace. It changes
by at most the Euclidean change in the boundary data. Only the
$378$ removal terms involve these data, so
\[
 \sqrt{K(p)}\ge\sqrt{703}-\sqrt{378/b_*}/1000
 >26-0.065>\sqrt{51\cdot13}.
\]
Consequently $K(p)>U_3(p,0)N(p)$ for the single twist. The two limits
of $B_i/x$ now have opposite signs, proving $c_\theta<0$ near $1/16$.
Continuity gives at least one zero of $c_\theta$. To plot
Figure~\ref{fig:shift}, we use the parametrization of
Figure~\ref{fig:size}(B), minimize~\eqref{eq:K} for both twists at
each size and substitute $D'=X_2'-X_3'$ into~\eqref{eq:shift}.

\paragraph{Higher orders.}
The boundary admits expansions to every fixed algebraic order even if optimal decoders
switch. For each size enumerate deterministic label choices with zero vacuum label. Drop
fast modes. Each resulting score is analytic near the crossing, with the same leading $S_L$
and strictly negative time derivative. Its threshold root is analytic by the implicit
function theorem. The optimized root is their maximum up to an exponentially small error,
uniformly there. For each pair of rules, one per size, their root difference has positive
$h$ derivative at $q=0$ and thus an analytic crossing $h_{ij}(q)$. Side two wins weakly for
the slow scores exactly when some rule $i$ beats every rule $j$, i.e., above or at
$\min_i\max_j h_{ij}(q)$. Finitely many analytic germs have fixed relative ordering for
small positive $q$ (or agree identically). Uniform transversality transfers this boundary
to the exact one up to $O(e^{-\delta'/q})$ for some $\delta'>0$.

\section{Consequences for passive storage}\label{sec:examples}
\subsection{Two thresholds for the same bath}\label{sec:twoexamples}
Fix $h=51/500$ and let $q$ decrease. At $\theta=0.9$, side three
delays the initial loss more effectively. At $\theta=0.5$, the slower
decay of the single-twist mode on side two matters more. To resolve
the small differences in Table~\ref{tab:thresholds}, we enclose each
root of $S_L(x)=z_\theta$ using only rational arithmetic.

Put $P_m(y)=\sum_{k=0}^m(-y)^k/k!$. For $y\ge0$ the integral
remainder gives $P_{2m+1}(y)\le e^{-y}\le P_{2m+2}(y)$. Write
$W_{L,m}(x)=1+2P_m(U_Lx)+P_m(V_Lx)$. For each displayed value
$\widehat X_L$, we set $\rho=5\times10^{-9}$ and verify that both
$W_{L,17}(\widehat X_L-\rho)$ and $W_{L,18}(\widehat X_L+\rho)$
are positive and that
\[
 \frac{W_{L,17}(\widehat X_L-\rho)^2}{16}>
 \theta>
 \frac{W_{L,18}(\widehat X_L+\rho)^2}{16}.
\]
Strict decrease puts the root in the indicated interval. The two
intervals in each row are disjoint, so the ordering in
Figure~\ref{fig:size} persists for sufficiently small $q$ by
Section~\ref{sec:capacity} and Theorem~\ref{thm:main}.

\begin{table}[htb]
\centering
\setlength{\abovecaptionskip}{6pt}
\setlength{\belowcaptionskip}{12pt}
\caption{Limiting scaled lifetimes at $h=0.102$. Each root has been
enclosed within $5\times10^{-9}$ of the displayed value using rational
bounds on both exponentials. The last column counts physical qubits.}
\label{tab:thresholds}
\definecolor{testdigits}{HTML}{963D16}
\newcommand{\keyvalue}[1]{\textcolor{testdigits}{\mathbf{#1}}}
\newcommand{\besttime}[1]{%
  \begingroup\setbox0=\hbox{$#1$}%
  \resizebox{\wd0}{\height}{$\keyvalue{#1}$}\endgroup}
\small\centering
\renewcommand{\arraystretch}{1.16}
\setlength{\tabcolsep}{14pt}
\begin{tabular*}{0.90\linewidth}{@{\extracolsep{\fill}\hspace{\tabcolsep}}ccccc}
\toprule
Threshold $\theta$ & $X_2$ & $X_3$ & Optimal $L$ & $2L^2$\\
\midrule
$0.5$ & $\besttime{0.0088\,8884}$ & $0.0088\,6631$ & $\keyvalue{2}$ & $8$ \\
$0.9$ & $0.0012\,5288$ & $\besttime{0.0012\,5960}$ & $\keyvalue{3}$ & $18$ \\
\bottomrule
\end{tabular*}\par
\vspace{-11.96pt}
\end{table}

\subsection{A finite-temperature check of the displacement}
At $\theta=1/2$ the limiting crossing is
$h_{1/2}\simeq0.1015575821$. Substituting
$-\partial_q\lambda(0,h)$ for $CN-K$ in $T_L$ gives an independent
evaluation of~\eqref{eq:Bi} at this crossing. The two calculations,
one from the full generator and one from the four-defect energy, give
\[
 B_2\simeq0.00957889,\qquad B_3\simeq0.13261254,\qquad
 c_{1/2}\simeq2.41584956 .
\]
The positive difference $B_3-B_2$ moves the crossing toward larger
$h$ because $D'(h_{1/2})>0$.

For finite $q$, we retain all $8$ even syndromes at $L=2$ and
all $256$ at $L=3$. We use detailed balance to symmetrize the signed
generator for each nontrivial character and then diagonalize it. Maximizing the four Fourier scores at each
syndrome before summing in~\eqref{eq:decode} retains all decay modes
and recovers~\eqref{eq:three} at side two. In Table~\ref{tab:drift}, $\widehat h_{23}(q)$ denotes any crossing
of the two lifetimes in the interval certified below. The last column gives
difference quotients approaching $c_{1/2}$ as $q$ decreases.

\begin{table}[htb]
\centering
\setlength{\abovecaptionskip}{2pt}
\setlength{\belowcaptionskip}{9pt}
\caption{Finite-temperature displacement of the crossing at $\theta=1/2$.
Column three gives the linear approximation. Column four uses the full
finite-size calculation and the unrounded limiting crossing.}
\label{tab:drift}
\definecolor{testdigits}{HTML}{963D16}
\newcommand{\keyvalue}[1]{\textcolor{testdigits}{\mathbf{#1}}}
\small\centering
\renewcommand{\arraystretch}{1.16}
\setlength{\tabcolsep}{14pt}
\begin{tabular*}{0.90\linewidth}{@{\extracolsep{\fill}\hspace{\tabcolsep}}cccc}
\toprule
$q$ & $\widehat h_{23}(q)$ & $h_\theta+c_\theta q$ &
$(\widehat h_{23}(q)-h_\theta)/q$\\
\midrule
$10^{-3}$ & $0.1039\,\keyvalue{909\,992}$ & $0.1039\,734\,317$ & $\keyvalue{2.433\,417}$ \\
$10^{-4}$ & $0.1017\,\keyvalue{993\,421}$ & $0.1017\,991\,671$ & $\keyvalue{2.417\,600}$ \\
$10^{-5}$ & $0.1015\,\keyvalue{817\,424}$ & $0.1015\,817\,406$ & $\keyvalue{2.416\,025}$ \\
\bottomrule
\end{tabular*}\par
\vspace{-15pt}
\end{table}

\begingroup
\setlength{\abovedisplayskip}{7pt plus 2pt minus 2pt}
\setlength{\belowdisplayskip}{7pt plus 2pt minus 2pt}
\setlength{\belowdisplayshortskip}{5pt plus 2pt minus 2pt}
\paragraph{Enclosing the finite-temperature crossings.}
We bound the rounding errors in columns two and four of
Table~\ref{tab:drift} by a separate calculation on the joint
syndrome and winding label. With $B=1$, let $Q$ be the ordinary
generator on $32$ states at $L=2$ or $1024$ states at $L=3$.
Start with the singleton $o=(0,0)$ and its complement. For each
state, sum its generator row over each current target class,
separately for the coefficients of $A,H,B$. Split each class by
equality of the resulting vectors and repeat until no class splits.
For the matrix $P$ of class indicators, this verifies
$QP=P\bar Q$ coefficient by coefficient, with $\bar Q$ of dimension
$d=9$ or $44$, respectively. Since $o$ remains a singleton,
$e^{tQ}P=P e^{t\bar Q}$ recovers the entire column indexed by $o$.
Detailed balance then gives
\[
 p_t(s,z)=q^{|s|/2}\big(e^{tQ}\big)_{(s,z),o}.
\]

For a rigorous error bound, set $R=2L^2$, $n=2^{110}$ and
$S=10^{62}$. Each bond has rate at most one, so
$J=I+\bar Q/R$ is stochastic. At the test times $u=Rt/n\le1$.
The matrices $e^{t\bar Q/n}$ and $I+t\bar Q/n$ are mixtures of
powers of $J$ with Poisson and Bernoulli weights of mean $u$.
The $\ell^1$ distance between these weights is
$2u(1-e^{-u})\le2u^2$. Round $I+t\bar Q/n$ down entrywise to
multiples of $1/S$ and square $110$ times, rounding down after
each square. Let $E_k$ be the maximum absolute row-sum norm of the
error relative to $e^{2^kt\bar Q/n}$ after $k$ squarings. Squaring
substochastic matrices at most doubles their distance in this norm, so
\[
 E_0\le 2u^2+d/S,\qquad E_{k+1}\le 2E_k+d/S,\qquad
 E_{110}\le \frac{2(Rt)^2}{n}+\frac{(2n-1)d}{S}.
\]
Taking a maximum over labels is $1$-Lipschitz in the supremum norm.
Thus the error in $\sum_s\max_z p_t(s,z)$ is at most
$E_{110}\sum_{s\ {\rm even}}q^{|s|/2}$. We intersect the resulting
interval with $[0,\infty)$ and square its endpoints to bound $F_L(t)$.
\par\endgroup

For each $q$ in Table~\ref{tab:drift}, we use the center $h_0$ and
scaled times $x_\pm$ in Table~\ref{tab:finitechecks} to evaluate both
fidelities at $h_\pm=h_0\pm10^{-14}$. The last six digits of $x_\pm$
are in bold.

\begin{table}[!b]
\centering
\setlength{\abovecaptionskip}{0pt}
\setlength{\belowcaptionskip}{8pt}
\caption{Interval centers and scaled test times for the finite-temperature crossings.}
\label{tab:finitechecks}
\definecolor{testdigits}{HTML}{963D16}
\newcommand{\taildigits}[1]{\textcolor{testdigits}{\mathbf{#1}}}
\small\centering
\renewcommand{\arraystretch}{1.16}
\setlength{\tabcolsep}{11pt}
\begin{tabular}{cccc}
\toprule
$q$ & $h_0$ & $x_-=h_-q t_-$ & $x_+=h_+q t_+$ \\
\midrule
$10^{-3}$ & $0.1039\,9099\,9213\,7610$ & $0.009\,059\,223\,803\,\taildigits{848\,123}$ & $0.009\,059\,223\,803\,\taildigits{849\,232}$ \\
$10^{-4}$ & $0.1017\,9934\,2134\,6363$ & $0.008\,873\,592\,812\,\taildigits{529\,520}$ & $0.008\,873\,592\,812\,\taildigits{530\,625}$ \\
$10^{-5}$ & $0.1015\,8174\,2374\,7656$ & $0.008\,855\,150\,779\,\taildigits{077\,472}$ & $0.008\,855\,150\,779\,\taildigits{078\,577}$ \\
\bottomrule
\end{tabular}\par
\end{table}

At $h_-$ the bounds give $F_2(t_-)<1/2<F_3(t_-)$, and at $h_+$ they give
$F_3(t_+)<1/2<F_2(t_+)$. Every margin exceeds $8\times10^{-15}$
after rounding. Strict decrease in time and continuity of both
lifetimes in $h$ give at least one crossing in each interval.

To enclose the limiting crossing $h_{1/2}$, write
\[
 R_{L,m}(x,h)=
 \frac{\big[1+2P_m(U_L(h,0)x)+P_m(V_L(h,0)x)\big]^2}{16}.
\]
At the two rational test points in Table~\ref{tab:limitchecks}, the
bracketed expression is positive for $m=25,26$. The Taylor bounds
of Section~\ref{sec:twoexamples} therefore give
$R_{L,25}\le(1+S_L(x,h))^2/16\le R_{L,26}$.

\begin{table}[!htb]
\centering
\setlength{\abovecaptionskip}{3pt}
\setlength{\belowcaptionskip}{9pt}
\caption{Rational test points and Taylor bounds for the limiting crossing $h_{1/2}$.}
\label{tab:limitchecks}
\definecolor{testdigits}{HTML}{963D16}
\newcommand{\taildigits}[1]{\textcolor{testdigits}{\mathbf{#1}}}
\small\centering
\renewcommand{\arraystretch}{1.16}
\setlength{\tabcolsep}{11pt}
\begin{tabular*}{0.90\linewidth}{@{\extracolsep{\fill}\hspace{\tabcolsep}}ccc}
\toprule
$h$ & $x$ & Bounds at $(x,h)$ \\
\midrule
$0.101\,557\,582\,129\,\taildigits{266\,058}$ & $0.00\,885\,310\,301\,842\,\taildigits{464\,908}$ & $R_{2,26}<1/2<R_{3,25}$ \\
$0.101\,557\,582\,129\,\taildigits{266\,258}$ & $0.00\,885\,310\,301\,842\,\taildigits{466\,015}$ & $R_{3,26}<1/2<R_{2,25}$ \\
\bottomrule
\end{tabular*}\par
\vspace{-4pt}
\end{table}

All four margins exceed $8\times10^{-17}$. To check them in rational
arithmetic, start with $z=1$ and replace $z$ by $1-yz/k$ for
$k=m,m-1,\ldots,1$ to obtain $P_m(y)$. By strict decrease in $x$, the first row of
Table~\ref{tab:limitchecks} gives $X_2<x<X_3$ and the second gives
$X_3<x<X_2$. Since the limiting crossing is unique, this change of order implies
\[
 0.101557582129266058<h_{1/2}<0.101557582129266258 .
\]
If $[\ell,u]$ is the finite-$q$ interval and $[\ell_0,u_0]$ the limiting
one, then
\[
 \frac{\ell-u_0}{q}\le
 \frac{\widehat h_{23}(q)-h_{1/2}}{q}
 \le\frac{u-\ell_0}{q}.
\]
These bounds certify the rounding in columns two and four of
Table~\ref{tab:drift}. Column three is the linear prediction.
The finite tests leave uniqueness and optimality over larger sizes
open at these three values of $q$.

\subsection{Scope and open questions}
We compare square tori with fixed ground-space encoding and two
independent, identical error sectors. Parallel bonds at $L=2$ are
distinct qubits. If $L\ge3$ is required, the strict capacity bounds
select side three for every fixed threshold at sufficiently low
temperature. Repeated recovery, correlated jumps or unequal sector
rates could change this conclusion.

The choice between eight and eighteen qubits is asymptotic.
Theorem~\ref{thm:main} fixes $\theta$ before taking $q$ small, and the
required bound on $q$ may depend on how close $\theta$ is to either
endpoint.

At side two, parallel bonds can erase information on the creation
time scale before any hop (Proposition~\ref{prop:two}). At side three,
four-defect states affect the leading lifetime along $H=A$. Near the
positive limiting crossing they enter the first correction, together
with information recoverable from nonempty syndromes. Two open
questions are how the boundary moves when $c_\theta=0$ and how
unequal baths affect the optimal size.

\section*{Code availability}
All relevant source codes are available from the authors upon request.

\section*{Use of AI-assisted tools}
During the preparation of this work the authors used ChatGPT (GPT-6.3 Astra, OpenAI) for language editing, to write the code that draws the figures, and to format the LaTeX source. After using these tools, the authors reviewed and edited the content as needed and take full responsibility for the content of the published article.

\end{document}